\documentclass[preprint,12pt]{elsarticle}

\usepackage{amsmath,amssymb}
\usepackage{graphicx}
\usepackage{booktabs}
\usepackage{xcolor}
\usepackage{url}
\usepackage{tikz}
\usetikzlibrary{arrows.meta,calc,positioning,decorations.pathreplacing,shapes.geometric}
\usepackage[colorlinks=true,citecolor=blue,linkcolor=blue,urlcolor=blue]{hyperref}
\biboptions{sort&compress}
\usepackage{lineno}
\AtBeginDocument{%
  \let\FADEoldeq\equation\let\FADEoldendeq\endequation
  \renewenvironment{equation}{\linenomath\FADEoldeq}{\FADEoldendeq\endlinenomath}}

\newcommand{\kms}{km\,s$^{-1}$}

\journal{Acta Astronautica}

\begin{document}


\begin{frontmatter}

\title{Family-archive differential evolution for two-impulse Earth--Moon transfers in the bicircular four-body problem}

\author[unesp]{Gabriel A. Carit\'a\corref{cor}}
\ead{ga.carita@unesp.br}
\author[uda]{Safwan Aljbaae}
\author[inpe]{Let\'icia C. S. de Souza}
\author[inpe,rudn]{Antonio F.~B.~A.~Prado}
\cortext[cor]{Corresponding author}
\affiliation[unesp]{organization={Instituto de Geoci\^encias e Ci\^encias Exatas (IGCE), Universidade Estadual Paulista (UNESP)},
            addressline={Av. 24-A, 1515},
            postcode={13506-900},
            city={Rio Claro},
            state={SP},
            country={Brazil}}
\affiliation[uda]{organization={Instituto de Astronom\'ia y Ciencias Planetarias, Universidad de Atacama},
            addressline={Copayapu 485},
            city={Copiap\'o},
            country={Chile}}
\affiliation[inpe]{organization={Divis\~ao de P\'os-Gradua\c{c}\~ao, Instituto Nacional de Pesquisas Espaciais (INPE)},
            addressline={Av. dos Astronautas, 515},
            postcode={12227-310},
            city={S\~ao Jos\'e dos Campos},
            state={SP},
            country={Brazil}}
\affiliation[rudn]{organization={Peoples' Friendship University of Russia Named after Patrice Lumumba (RUDN University)},
            addressline={6, Miklukho-Maklaya Str.},
            postcode={117198},
            city={Moscow},
            country={Russia}}

\begin{abstract}
In the planar bicircular restricted four-body problem, the locally optimal two-impulse transfers from a low Earth orbit to the Moon form many families, which differ in the revolutions around the Earth, the lunar encounters and the side of the lunar orbit where the transfer develops. The cheapest published transfers were found by grid searches of more than $10^{7}$ sampled trajectories followed by gradient-based optimisation, while a differential evolution (DE) with a single population tends to converge to the first family that captures it, not necessarily the cheapest. In this work, we present FADE (Family-Archive Differential Evolution), which keeps candidate families apart and improves them side by side. It combines i) an archive of cells spanning flight time and departure angle, each holding its two best transfers; ii) an adaptive DE with a portfolio of seven strategies that take their vectors from the population, the archive and the sample pool; iii) a sample pool built from the two-body geometry of a departure that meets the Moon; and iv) episodes that renew the population and keep the archive. The arrival condition is solved inside each evaluation by adjusting the departure speed. We compare FADE with nine methods (jSO, L-SHADE, MP-AIDEA and six DEs of BlackBoxOptim) on six problems: the classical transfer to a 100 km lunar orbit, transfers to three distant retrograde orbits (DROs), a published benchmark transfer to the DRO in 2:1 resonance with the synodic month and a transfer to a periodic orbit of the bicircular model in the same resonance. Each method was run 48 times on each problem with 400\,000 evaluations (about 5 to 9 million propagations for FADE, since each evaluation includes the repair of the arrival), and the best transfers were re-integrated with an independent code. FADE has the lowest median $\Delta v$ in all six problems, with the difference detected in all 54 paired statistical comparisons. In the lunar orbit problem, the median of FADE is 3771.8 m/s, while the other methods stall near a common local minimum (medians of 3818.5--3831.9 m/s); 21 of its 48 runs reach the minimum published by the work that defined the problem, 3769.3 m/s, compared with none of the 432 runs of the competitors, and its best flight-time--$\Delta v$ front passes through a cheaper transfer published later, 3764.2 m/s at 92.5 days. In the 2:1 DRO problem, 45 of its 48 runs end within 1\% of the published minimum. A run takes about half an hour on one core of a dedicated machine, and with eight independent runs the probability of reaching 3769.3 m/s is about 99\% (94--99.9\%). Removing the archive of families increases $\Delta v$ by 36 to 84 m/s (median of the paired differences). These results show that, when families are kept apart, a metaheuristic whose outer search uses no gradients and no grid search, with the arrival solved inside each evaluation by secant or Newton steps, reaches or comes close to the cheapest published transfers in most of its runs. The archive is independent of the repair of the arrival, which is specific to two-impulse transfers; the extension to transfers with more impulses or with low thrust is the next step.
\end{abstract}

\begin{keyword}
Earth--Moon transfers \sep Bicircular restricted four-body problem \sep Differential evolution \sep Distant retrograde orbits \sep Quality-diversity archive
\end{keyword}

\end{frontmatter}

\section{Introduction}\label{sec:intro}

Optimisation is a fundamental process in astrodynamics, in which we look for the trajectory that reaches a given target with the smallest cost, usually measured by the total velocity change $\Delta v$. Among the numerical approaches to this problem, two are widely used: nonlinear programming (NLP), which uses gradient information, and metaheuristics \citep{shirazi2018spacecraft}. NLP has been used in many works on Earth--Moon transfers \citep{topputo2013optimal,oshima2019low}, and it converges rapidly to a local minimum, but its result depends on the quality of the initial guess. When the objective function is nonlinear and has many local minima, as in the transfers that use the gravity of several bodies, a poor initial guess leads the method to a local minimum rather than to the global one, and obtaining a suitable guess can be as difficult as the optimisation. Metaheuristics are stochastic search methods that treat the problem as a black box: they need neither derivatives nor a detailed knowledge of the model, and they modify a set of candidate solutions at each iteration by combining two mechanisms, the exploration of large regions of the search space and the exploitation of the promising regions already visited \citep{blum2003metaheuristics}.

Low-energy transfers to the Moon are a typical case of this difficulty. They use the gravitational attraction of the Sun to change the orbit of the spacecraft far from the Earth, so that the spacecraft arrives at the Moon with a lower relative speed and the insertion impulse is smaller than in a direct transfer, at the cost of a longer flight time. The first transfers of this kind used the ballistic capture by the Moon \citep{belbruno1993sun}; \citet{koon2001low} later built them from the invariant manifolds of two three-body problems, the Sun--Earth and the Earth--Moon systems, and \citet{yagasaki2004sun} computed transfers perturbed by the Sun with low energy and moderate flight time in a model similar to the one of this work. The planar bicircular restricted four-body problem (PBRFBP) \citep{simo1995bicircular}, in which the Earth, the Moon and the Sun move on circular orbits in the same plane, is the simplest model that contains this effect. \citet{topputo2013optimal} used it to compute two-impulse transfers from a low Earth orbit (LEO) of 167~km to a circular low lunar orbit (LLO) of 100~km with flight times of up to 100 days, and the cheapest of them costs 3769.3~m/s, 175.5~m/s less than the 4.6-day Hohmann-like transfer of the same work. \citet{oshima2019low} extended the search to flight times of up to 200 days and found cheaper transfers, and \citet{wang2025mechanism} studied, in the same model, the transfers from a LEO to the distant retrograde orbit (DRO) whose period is half the synodic month.

The solutions of these problems form many families of locally optimal transfers. Within a family, the transfer changes continuously with the flight time, and the families differ in the number of revolutions around the Earth before the lunar encounter, in the lunar flybys and in the side of the lunar orbit on which the transfer develops. To find them, \citet{topputo2013optimal} optimised about $4.7\times10^{7}$ first guesses by direct transcription and multiple shooting, \citet{oshima2019low} sampled about $9.3\times10^{7}$ initial conditions, and \citet{wang2025mechanism} combined about $6.5\times10^{7}$ forward segments from the LEO with $6.5\times10^{9}$ backward segments from the DRO. These grid searches map the families over the whole range of flight times, but they require a problem-specific grid and a large number of propagations.

Among the metaheuristics, differential evolution (DE) \citep{storn1997differential} and its adaptive variants, such as SHADE \citep{tanabe2013success}, L-SHADE \citep{tanabe2014improving} and jSO \citep{brest2017single}, are among the reference methods in evolutionary computation, and the inflationary DE \citep{vasile2011inflationary} and its multi-population version MP-AIDEA \citep{di2020adaptive} were developed for space trajectory design. \citet{carita2025investigation} computed two-impulse transfers from a LEO to retrograde co-orbital orbits in the Earth--Moon system and showed that these transfers can be discontinuous and complex, since the close encounters with the Moon and with the Earth increase the nonlinearity of the problem. With a population of 300 individuals and about 1 to 1.5 million evaluations, the search had difficulty converging for the higher-energy transfers. \citet{carita2026comparison} then compared, for the same kind of transfers in the bicircular model, DE variants, particle swarm optimisation, simulated annealing and other metaheuristics against a random search, with a population of 60\,000 individuals and 105 million evaluations per algorithm. The DE variants had the best performance, and the transfers found were cheaper than those of \citet{carita2025investigation}, but the long transfers were sensitive to small perturbations of the initial conditions.

These results show that a metaheuristic can find the cheap transfers when the search is sufficiently intensive, but they also reveal two limitations of a single-population DE in this kind of problem. The first is the loss of diversity. The population tends to converge to the first family whose basin captures it, which is not necessarily the cheapest, and the information about the other families is lost when the population contracts; to reach the other families, the population and the budget have to grow. The second limitation is the sensitivity of the arrival to the departure: on the long transfers, a change of $10^{-10}$ in the speed ratio at departure moves the arrival point by thousands of kilometres, so that a metaheuristic that imposes the arrival by a penalty has to find, simultaneously, a transfer that reaches the target and one that is cheap.

Keeping several good solutions during the search is an old aim of evolutionary computation: the niching variants of DE divide the population into groups that stay near different minima \citep{das2011real}, the restart methods, such as MP-AIDEA, begin the search again with new populations \citep{di2020adaptive}, and monotonic basin hopping, which alternates local optimisations with perturbations of the current minimum, has been used for space trajectories \citep{addis2011global,yam2011low}. The quality-diversity methods \citep{pugh2016quality}, such as MAP-Elites \citep{mouret2015illuminating}, keep the best solution found in each cell of a grid defined over descriptors of the solutions, so that different kinds of solutions are kept apart, and \citet{choi2021self} combined this archive with the mutation of DE. Adding an archive to DE is therefore not new; the method proposed in this work combines these ideas in a way adapted to the transfer problems (Sect.~\ref{sec:fade}).

In this work, we propose FADE (Family-Archive Differential Evolution), a DE for two-impulse Earth--Moon transfers that keeps candidate families of solutions apart in an archive of cells over two physical descriptors of a transfer, the flight time and the departure angle, and improves them side by side. FADE starts the search from a sample pool built from the two-body geometry of a departure that meets the Moon, and the arrival condition is solved inside each evaluation by adjusting the departure speed. We compare FADE with nine methods (jSO, L-SHADE, MP-AIDEA and six DE variants of BlackBoxOptim \citep{feldt_blackboxoptim}), with 48 runs of 400\,000 evaluations on each of six problems: the LLO problem of \citet{topputo2013optimal}, transfers to three DROs, the 2:1 DRO problem of \citet{wang2025mechanism} and a transfer to a periodic orbit of the bicircular model. We also compare the transfers found with those published in the literature.

The paper is organised as follows. Section~\ref{sec:model} presents the dynamical model, and Sect.~\ref{sec:problems} the transfer problems, the repair of the arrival condition and the verification of the solutions. Section~\ref{sec:fade} describes FADE, and Sect.~\ref{sec:experiments} the competitors, the budget of the runs and the statistics. Section~\ref{sec:results} presents the results, Sect.~\ref{sec:discussion} discusses them and the limitations of the study, and Sect.~\ref{sec:conclusions} gives the conclusions. The supplementary material contains the details of the penalty and of the repair, the verification of the transfers, the pseudocode of FADE with the details of its implementation, the implementations of the competitors, the design rounds of FADE, the complete ablation with 50\,000 evaluations and the decision vectors of the cheapest transfers.

\section{Dynamical model}\label{sec:model}

In this section, we describe the dynamical model, its parameters and the numerical integration used in all the problems of this work.

We use the planar bicircular restricted four-body problem (PBRFBP) in the form adopted by \citet{topputo2013optimal}, based on the bicircular model of \citet{simo1995bicircular}. A massless spacecraft moves under the attraction of the Earth, the Moon and the Sun. The Earth and the Moon move on circular orbits around their barycentre, the barycentre moves on a circular orbit around the Sun in the same plane, and the Sun does not perturb the motion of the Earth and the Moon. In the normalised units of the Earth--Moon system (Table~\ref{tab:constants}) and in the frame that rotates with the Earth--Moon line, the Earth and the Moon are fixed at $(-\mu,0)$ and $(1-\mu,0)$, and the Sun moves on a circle of radius $\rho$ with phase
\begin{equation}
\theta(t)=\omega_S\,t,
\label{eq:theta}
\end{equation}
where $\omega_S<0$ is the angular velocity of the Sun in the rotating frame. The initial time $t_i$ of a transfer fixes the initial position of the Sun, $\theta_i=\omega_S t_i$, and the solar geometry repeats after one synodic month, $2\pi/|\omega_S|=6.79$ TU (29.53 days). The equations of motion are
\begin{equation}
\ddot{x}-2\dot{y}=\frac{\partial\Omega_4}{\partial x},\qquad
\ddot{y}+2\dot{x}=\frac{\partial\Omega_4}{\partial y},
\label{eq:eom}
\end{equation}
with the effective potential given by
\begin{equation}
\begin{split}
\Omega_4={}&\frac{x^2+y^2}{2}+\frac{1-\mu}{r_1}+\frac{\mu}{r_2}+\frac{\mu(1-\mu)}{2}\\
&+\frac{m_S}{r_3}-\frac{m_S}{\rho^2}\left(x\cos\theta+y\sin\theta\right),
\end{split}
\label{eq:omega4}
\end{equation}
where $r_1$, $r_2$ and $r_3$ are the distances of the spacecraft to the Earth, the Moon and the Sun, $m_S$ is the mass of the Sun in units of the Earth--Moon mass, and the last term is the indirect term, which accounts for the acceleration of the Earth--Moon barycentre towards the Sun. With $m_S=0$, Eqs.~(\ref{eq:eom})--(\ref{eq:omega4}) reduce to the planar circular restricted three-body problem (CR3BP), which we use to define the distant retrograde orbits (DROs) of Sect.~\ref{sec:problems}.

\begin{table}[tbp]
\centering
\caption{Parameters of the PBRFBP and units, taken from \citet[Table 3]{topputo2013optimal}.}\label{tab:constants}
\small
\begin{tabular}{lll}
\toprule
Quantity & Symbol & Value \\
\midrule
Earth--Moon mass parameter & $\mu$ & $1.21506683\times10^{-2}$ \\
Mass of the Sun & $m_S$ & $3.28900541\times10^{5}$ \\
Sun--(Earth+Moon) distance & $\rho$ & $3.88811143\times10^{2}$ \\
Angular velocity of the Sun (rotating frame) & $\omega_S$ & $-9.25195985\times10^{-1}$ \\
Unit of distance (Earth--Moon distance) & DU & $384\,405$ km \\
Unit of time & TU & $4.34811305$ days \\
Unit of velocity & VU & $1.02323281$ \kms \\
Earth and Moon radii & $R_E$, $R_M$ & $6378$ km, $1738$ km \\
\bottomrule
\end{tabular}
\end{table}

The equations of motion are integrated with the eighth-order Runge--Kutta method DOP853 with adaptive step size \citep{hairer1993solving}. During the optimisations, the relative and absolute tolerances are $10^{-12}$; the solutions are then verified at $10^{-12}$ and $10^{-13}$ (Sect.~\ref{sec:verification}). A trajectory is stopped and rejected when its altitude above the Earth or the Moon falls below 50 km, the minimum altitude of this work, a condition checked after every accepted step of the integrator (Sect.~\ref{sec:overall} reports the few transfers that dip below it between two steps), and as an escape when its distance to the Earth--Moon barycentre exceeds 10 DU ($3.8\times10^{6}$ km).
\section{Transfer problems and formulation}\label{sec:problems}

\begin{figure}[tbp]
\centering
\resizebox{\ifdim\width>\linewidth\linewidth\else\width\fi}{!}{%
\begin{tikzpicture}[>={Stealth[length=2.2mm]}, font=\small,
    axis/.style={->, gray!70, thin},
    imp/.style={->, very thick, red!75!black},
    tra/.style={thick, dashed, black!75},
    tgt/.style={thick, green!45!black},
    sun/.style={orange!85!black}]
  \begin{scope}
    \node[anchor=west, font=\small\bfseries] at (-1.45,2.45) {(a) LLO};
    \draw[axis] (-1.45,0) -- (6.0,0) node[above left, inner sep=1pt] {$x$};
    \draw[axis] (0,-2.35) -- (0,2.2) node[below left, inner sep=1pt] {$y$};
    \draw[->, thick, sun] (0,0) -- (35:1.9) node[right, inner sep=2pt] {to the Sun};
    \draw[sun] (1.05,0) arc (0:35:1.05);
    \node[sun] at (17:1.38) {$\theta_i$};
    \draw[->, sun] (56:1.9) arc (56:41:1.9);
    \node[sun, anchor=south west, inner sep=1pt] at (60:1.9) {$\omega_S<0$};
    \draw[blue!60!black] (0,0) circle (0.55);
    \fill[blue!60] (0,0) circle (0.2);
    \node[blue!50!black, anchor=east] at (-0.6,0.42) {Earth};
    \node[blue!50!black] at (320:0.88) {LEO};
    \draw[gray!80!black] (0.36,0) arc (0:220:0.36);
    \node at (100:0.78) {$\alpha$};
    \coordinate (D) at (220:0.55);
    \draw (0,0) -- (D);
    \fill (D) circle (0.06);
    \draw[imp] (D) -- ++(310:0.95) node[right, inner sep=2pt] {$\Delta v_1$ ($\beta$)};
    \draw[tra] (D) .. controls (0.25,-3.0) and (3.4,-0.42) .. (4.6,-0.38);
    \node at (2.15,-1.95) {flight time $\delta$};
    \draw[tgt] (4.6,0) circle (0.38);
    \fill[gray!70] (4.6,0) circle (0.15);
    \node[anchor=south] at (4.6,0.42) {Moon};
    \fill (4.6,-0.38) circle (0.06);
    \draw[imp] (4.6,-0.38) -- ++(0.75,0) node[right, inner sep=2pt] {$\Delta v_2$};
    \node[anchor=north, align=center, inner sep=2pt] at (4.75,-0.48) {periselene\\ $r_p=r_f$};
  \end{scope}
  \begin{scope}[xshift=7.75cm]
    \node[anchor=west, font=\small\bfseries] at (-1.45,2.45) {(b) DRO};
    \draw[axis] (-1.45,0) -- (6.0,0) node[above left, inner sep=1pt] {$x$};
    \draw[axis] (0,-2.35) -- (0,2.2) node[below left, inner sep=1pt] {$y$};
    \draw[blue!60!black] (0,0) circle (0.55);
    \fill[blue!60] (0,0) circle (0.2);
    \node[blue!50!black, anchor=east] at (-0.6,0.42) {Earth};
    \coordinate (D) at (220:0.55);
    \fill (D) circle (0.06);
    \draw[imp] (D) -- ++(310:0.95) node[below left, inner sep=1pt] {$\Delta v_1$};
    \draw[tgt] (4.6,0) ellipse (0.95 and 1.7);
    \draw[->, tgt] ($(4.6,0)+(95:0.95 and 1.7)$) arc (95:62:0.95 and 1.7);
    \node[green!45!black, anchor=west] at (5.45,1.35) {DRO};
    \fill[gray!70] (4.6,0) circle (0.15);
    \node[anchor=south west, inner sep=2pt] at (4.68,0.08) {Moon};
    \fill[green!45!black] (3.65,0) circle (0.06);
    \draw[<->] (3.65,-0.62) -- (4.6,-0.62);
    \draw[gray, thin] (3.65,-0.08) -- (3.65,-0.72);
    \draw[gray, thin] (4.6,-0.2) -- (4.6,-0.72);
    \node[anchor=north] at (4.12,-0.64) {$d_x$};
    \coordinate (A) at ($(4.6,0)+(145:0.95 and 1.7)$);
    \draw[->, tgt] ($(4.6,0)+(180:1.22 and 1.97)$) arc (180:147:1.22 and 1.97);
    \node[green!45!black, anchor=east] at ($(4.6,0)+(165:1.25 and 2.0)$) {$\tau$};
    \draw[tra] (D) .. controls (1.1,-2.7) and (2.3,1.9) .. (A);
    \fill (A) circle (0.06);
    \draw[imp] (A) -- ++(120:0.75) node[above, inner sep=2pt] {$\Delta v_2$};
  \end{scope}
\end{tikzpicture}%
}
\caption{Variables of the transfer problems in the Earth--Moon rotating frame (not to scale). The spacecraft leaves the LEO at the angle $\alpha$ with a tangential impulse $\Delta v_1$ that sets the speed ratio $\beta$; the Sun, at the phase $\theta_i$ at departure, rotates clockwise ($\omega_S<0$). After the flight time $\delta$, the second impulse $\Delta v_2$ places the spacecraft (a) on the circular lunar orbit at a periselene, or (b) on the curve of a DRO of the CR3BP, with the velocity of the DRO at the phase $\tau$ measured from the crossing of the $x$ axis on the Earth side, where the DRO is at the distance $d_x$ from the Moon. The dashed curves only illustrate the transfer.}
\label{fig:sketch}
\end{figure}
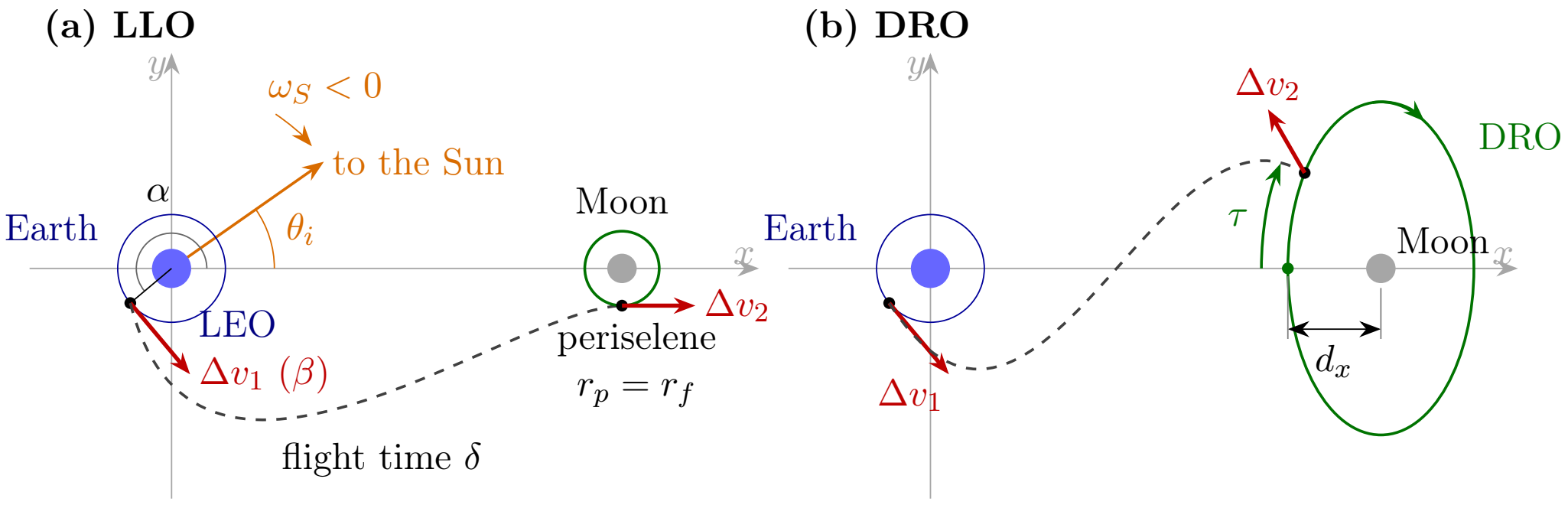

In this section, we define the six transfer problems used to test the algorithms, the decision variables, the objective function and the way in which the arrival condition is imposed. Every problem is a two-impulse transfer that starts with a tangential impulse on a circular low Earth orbit (LEO) and ends with a second impulse that gives the spacecraft the velocity of the target orbit at the arrival point. The problems differ in the target, in the altitude of the LEO and in the maximum flight time (Table~\ref{tab:problems}), and they share the property that motivates this work: their locally optimal solutions are organised in many families, which differ in the number of revolutions around the Earth, in the lunar encounters and in the side of the lunar orbit on which the transfer develops, as \citet{topputo2013optimal} showed for the LLO problem. Figure~\ref{fig:sketch} shows the variables of the problems.

\subsection{Departure}\label{sec:departure}

As in \citet{topputo2013optimal}, the spacecraft leaves a circular LEO of radius $r_0=R_E+h_0$ with an impulse parallel to its circular velocity. The departure state in the rotating frame is given by
\begin{equation}
\begin{split}
&x_0=r_0\cos\alpha-\mu,\qquad y_0=r_0\sin\alpha,\\
&\dot{x}_0=-(v_0-r_0)\sin\alpha,\qquad \dot{y}_0=(v_0-r_0)\cos\alpha,
\end{split}
\label{eq:departure}
\end{equation}
where $\alpha$ is the angle between the Earth--Moon line and the position of the spacecraft on the LEO, and $v_0=\beta\sqrt{(1-\mu)/r_0}$ is the speed after the impulse in an inertial frame centred on the Earth; the term $r_0$ removes the velocity of the rotating frame, whose angular velocity is one in normalised units. The ratio $\beta$ between the speed after the impulse and the circular speed is one for the circular LEO and $\sqrt{2}$ for the escape speed of the two-body problem, so that the cost of the departure is
\begin{equation}
\Delta v_1=(\beta-1)\sqrt{\frac{1-\mu}{r_0}}.
\label{eq:dv1}
\end{equation}
A transfer is then defined by the vector $\mathbf{x}=(\alpha,\beta,\theta_i,\delta)$, where $\theta_i$ is the initial phase of the Sun (Eq.~(\ref{eq:theta})) and $\delta$ is the flight time, with the bounds $\alpha,\theta_i\in[0,2\pi]$, $\beta\in[1,\sqrt{2}]$ and $\delta\in[0,\delta_{\max}]$ of \citet{topputo2013optimal}. The angles $\alpha$ and $\theta_i$ are periodic variables. For the targets with a free phase on the arrival orbit (DROs of the CR3BP), a fifth variable $\tau\in[0,1)$ gives the arrival point (Sect.~\ref{sec:dro}).

\subsection{Low lunar orbit}\label{sec:llo}

The first problem, which we call LLO, is the transfer of \citet{topputo2013optimal}: departure from a LEO of altitude $h_0=167$ km and insertion into a circular lunar orbit of altitude $h_f=100$ km with a tangential impulse, and with flight times of up to 100 days. At the final time, the spacecraft must be at the distance $r_f=R_M+h_f$ from the Moon with zero radial velocity relative to the Moon, and the insertion impulse is given by
\begin{equation}
\Delta v_2=\left|\,w-\sqrt{\frac{\mu}{r_f}}\,\right|,
\label{eq:dv2llo}
\end{equation}
where $w$ is the speed of the spacecraft relative to the Moon in a frame with inertial orientation. At the periselene the velocity is perpendicular to the radius, so Eq.~(\ref{eq:dv2llo}) is the tangential impulse that places the spacecraft on a circular orbit that turns around the Moon in the same direction as its arrival. In the cheapest transfers of this work $w>\sqrt{\mu/r_f}$ (for example, $w\approx2.26$ km/s against 1.63 km/s for the cheapest LLO transfer of this work, Sect.~\ref{sec:literature}), and the impulse reduces the speed. Since the two arrival conditions together state that the final point is a periselene at $r_f$, we take as the final point the periselene nearest in time to $t_i+\delta$, located by bisection on the radial velocity within 1.5 TU of $t_i+\delta$ and before $t_i+\delta_{\max}$. The radial velocity is then zero by construction, and one condition is left, $r_p=r_f$, where $r_p$ is the distance of the periselene to the Moon. In Eq.~(\ref{eq:dv2llo}), $w$ is the speed at the periselene reached by the transfer, at the distance $r_p$, while the circular speed is always that of the target radius $r_f$; after the repair described below, $r_p$ differs from $r_f$ by less than 0.1 km.

The usual way of imposing this condition in a metaheuristic is a penalty. For the LLO, the penalised objective is
\begin{equation}
f_p(\mathbf{x})=\Delta v_1+\Delta v_2+k_r\max\left(0,\,|r_p-r_f|-\varepsilon_r\right),
\label{eq:penalty}
\end{equation}
where $k_r=100$ m/s per km and $\varepsilon_r=0.5$ km. The value of $k_r$ is well above the sensitivity of $\Delta v$ to $r_p$ (up to $\approx10$ m/s per km in our tests), so that the minimum of $f_p$ is a feasible transfer. With a penalty, however, the algorithm has to find the arrival and the low cost at the same time, while the arrival is sensitive to the departure speed: on the long transfers of this work, a change of $10^{-10}$ in $\beta$ moves the arrival point by thousands of kilometres.

We therefore solve the arrival condition inside each evaluation. For a candidate $\mathbf{x}$, the function $g(b)=r_p(\alpha,b,\theta_i,\delta)-r_f$ is driven to zero by varying the speed ratio, starting from $b=\beta$, with a few secant steps and, when they fail, with a bracketing search closed by the Illinois method. When the root is found with $|g|<0.1$ km on a true periselene, the cost of the candidate is the $\Delta v_1+\Delta v_2$ of this transfer, without penalty, and the corrected $\beta$ and the flight time of the periselene are written back into $\mathbf{x}$, so that the algorithm continues the search from a feasible transfer; otherwise, the cost is $f_p$ of Eq.~(\ref{eq:penalty}). This is the repair approach of the evolutionary computation literature, here in its Lamarckian form, in which the repaired point replaces the candidate. In physical terms, the departure speed is adjusted so that the trajectory reaches the lunar orbit, much as the apogee is targeted in a two-body transfer. The repair needs several propagations per evaluation (a median of 12.5 for FADE in the LLO; Sect.~\ref{sec:cost}), and the points for which it fails keep the penalised cost. All the algorithms use the same repaired objective, and one repaired evaluation counts as one function evaluation in the budget.

The repair keeps $\beta$ within $[1,\sqrt{2}]$ and the periselene before $t_i+\delta_{\max}$, and it accepts a root only when the periselene varies continuously along $\beta$ between the candidate and the root, so that the trajectory does not pass to another periselene; when $g$ has several roots, it takes the first one found from $\beta$, and when no valid root is found, the candidate keeps its original $\beta$ and the penalised cost $f_p$. The repairs of the DRO problems follow the same rules, with the phase of the closest point of the DRO, instead of the time of the periselene, required to vary continuously. The details of the penalty and of the repair are given in Sect.~S1 of the supplementary material.

To show how the repair acts, we ran again the first eight runs of FADE of the final campaign in each problem with a record of the repair. The repair succeeds in 36 to 48\% of the evaluations, and, when it succeeds, the median change of $\beta$ is between $2\times10^{-9}$ and $7\times10^{-8}$ (Sect.~S1). These changes are small, but they are much larger than the $10^{-10}$ that moves the arrival by thousands of kilometres, and a search with the penalty alone has to find them by itself. Without the repair, FADE with the penalised objective of Eq.~(\ref{eq:penalty}) and the same number of propagations ($5\times10^{6}$ evaluations of one propagation each) reaches a median $\Delta v$ of 3865.0 m/s in the LLO, and the median of the paired differences with FADE with the repair is $+89.7$ m/s (detected); with episodes of 50\,000 evaluations, as in FADE, it is $+75.6$ m/s (detected), and none of the 96 runs with the penalty alone reaches the cheapest transfer of \citet{topputo2013optimal}.

\subsection{Distant retrograde orbits}\label{sec:dro}

The DROs are the family of planar periodic orbits of the CR3BP around the Moon that move in the retrograde sense in the rotating frame and are symmetric with respect to the $x$ axis. We identify a member of the family by the distance $d_x$ between the Moon and the point where the orbit crosses the $x$ axis on the Earth side, at $x_0=1-\mu-d_x$. The symmetric orbit through this point is found once, when the problem is built, by a Newton correction of $\dot{y}_0$ that makes the velocity perpendicular to the $x$ axis at the next crossing (this is part of the definition of the target, not of the transfer, which is optimised only by the metaheuristics). We use three DROs, DRO-55, DRO-70 and DRO-85, with $d_x=55$, 70 and 85 thousand km and periods of 10.46, 13.93 and 17.06 days, reached from the 167 km LEO of the LLO problem with flight times of up to 100 days.

In the PBRFBP, the DROs of the CR3BP are not periodic, and, as in \citet{wang2025mechanism}, the DRO of the CR3BP is used as the target: the transfer ends when the spacecraft reaches a point of the DRO, and the insertion impulse gives it the velocity of the DRO at that point. For the targets of the CR3BP (the three DROs above and the 2:1 DRO below), the problem is therefore the arrival at the DRO of the CR3BP, at a point of its curve and with its velocity, and not the insertion into an orbit of the PBRFBP on which the spacecraft would stay; the drift of a spacecraft placed on the 2:1 DRO is given below. The arrival point is given by the phase $\tau\in[0,1)$, the fraction of the period of the DRO measured from the crossing on the Earth side, so that $\mathbf{x}=(\alpha,\beta,\theta_i,\delta,\tau)$. The insertion impulse is given by
\begin{equation}
\Delta v_2=\left|\,\mathbf{v}(t_f)-\mathbf{v}_{\rm DRO}(\tau)\,\right|,
\label{eq:dv2dro}
\end{equation}
where $\mathbf{v}(t_f)$ is the velocity of the spacecraft at $t_f=t_i+\delta$ and $\mathbf{v}_{\rm DRO}(\tau)$ is the velocity of the DRO at the phase $\tau$, both in the rotating frame. The arrival condition is solved in the same way as for the LLO. The phase $\tau$ is replaced by the phase of the point of the DRO closest to the arrival position, and the signed distance between the arrival position and the DRO is driven to zero along $\beta$; the repair is accepted when this distance is below 0.1 km. The penalised objective has the form of Eq.~(\ref{eq:penalty}), with the distance to the target point in place of $|r_p-r_f|$.

The fifth problem, DRO 2:1, is the benchmark of \citet{wang2025mechanism}: departure from a LEO of altitude 200 km and arrival at the DRO of the CR3BP whose period is half the synodic month, $T=\pi/|\omega_S|=14.76$ days ($d_x=73\,775$ km, $x_0=0.7959292856$, $\dot{y}_0=0.5315242063$), with flight times of up to 200 days. As in that work, the target is the DRO of the CR3BP and the arrival can occur at any phase of the Sun. \citet{wang2025mechanism} use the same normalised model, but a time unit of 375\,197.58 s, obtained from the gravitational parameters of the Earth and the Moon, while the constants of Table~\ref{tab:constants} correspond to 375\,676.97 s, so that the same normalised transfer has a $\Delta v$ 0.128\% lower in our units, and their minimum of 3131.5 m/s at 194.86 days corresponds to 3127.5 m/s at 195.11 days in this work.\footnote{The normalised parameters $m_S$, $\rho$ and $\omega_S$ are the same in both works, and the mass parameters differ by $7\times10^{-6}$ in relative terms. All the values of \citet{wang2025mechanism} quoted in this work are converted to our units.} In the PBRFBP, a spacecraft placed on the 2:1 DRO of the CR3BP, at its crossing of the $x$ axis on the Earth side, drifts away from it by 10--124 thousand km within five periods, depending on the initial phase of the Sun (36 phases in our integrations; from other points of the DRO, it can exceed 140 thousand km). The 2:1 resonance between the DRO and the synodic month gives rise, in the PBRFBP, to periodic orbits with the period of the synodic month, $T_S=2\pi/|\omega_S|=29.53$ days, which make two loops around the Moon per period and are symmetric with respect to the $x$ axis when the Sun is on it. One of them is linearly stable, with the four eigenvalues of its monodromy matrix on the unit circle, $e^{\pm i\,63.51^\circ}$ and $e^{\pm i\,139.29^\circ}$, and crosses the $x$ axis on the Earth side when $\theta=0$; the other is unstable. The sixth problem, P-DRO 2:1, is the transfer from the LEO of 200 km to the stable orbit, found by a Newton shooting from the 2:1 DRO of the CR3BP and tabulated in time over one synodic period. Since the target point now depends on the epoch of the arrival, there is no free phase: $\mathbf{x}=(\alpha,\beta,\theta_i,\delta)$, the target is the point $\mathbf{z}(t_f)$ of the periodic orbit at $t_f$, and the repair drives the two components of the position error to zero by damped Newton steps on $(\beta,\delta)$, accepted when the error is below 0.1 km.

\begin{table}[tbp]
\centering
\caption{The six test problems. $h_0$: altitude of the LEO; $\delta_{\max}$: maximum flight time; $d$: number of decision variables. Reference: the cheapest transfer published in the work that defined the problem; for the LLO, \citet{oshima2019low} later published a cheaper one, 3764.2 m/s at 92.5 days (Sect.~\ref{sec:literature}). \textsuperscript{a}3131.5 m/s in the units of Wang et al.}\label{tab:problems}
\footnotesize
\begin{tabular}{lp{3.8cm}cccp{2.9cm}}
\toprule
Problem & Target & $h_0$ (km) & $\delta_{\max}$ (d) & $d$ & Reference \\
\midrule
LLO & circular lunar orbit, $h_f=100$ km & 167 & 100 & 4 & 3769.3 m/s \citep{topputo2013optimal} \\
DRO-55 & DRO of the CR3BP, $d_x=55\times10^3$ km & 167 & 100 & 5 & -- \\
DRO-70 & DRO of the CR3BP, $d_x=70\times10^3$ km & 167 & 100 & 5 & -- \\
DRO-85 & DRO of the CR3BP, $d_x=85\times10^3$ km & 167 & 100 & 5 & -- \\
DRO 2:1 & DRO of the CR3BP, $T=14.76$ d & 200 & 200 & 5 & 3127.5 m/s\textsuperscript{a} \citep{wang2025mechanism} \\
P-DRO 2:1 & periodic orbit of the PBRFBP, $T_S=29.53$ d & 200 & 200 & 4 & -- \\
\bottomrule
\end{tabular}
\end{table}

\subsection{Verification and the front of solutions}\label{sec:verification}

At the end of each run, the best transfer is propagated again with tolerances of $10^{-12}$ and $10^{-13}$, and it is accepted when neither propagation ends in an impact or an escape and the propagation at $10^{-13}$ reaches the target within 1 km (for the LLO, also with a radial velocity below 1 m/s); the $\Delta v$ of the propagation at $10^{-13}$ is then the verified $\Delta v$ of the run. On the long transfers with lunar flybys, the error of the integration is amplified by the sensitivity of the trajectory, and the arrivals of the two propagations can differ by 1--60 km while the $\Delta v$ differs by hundredths of m/s. Neither propagation is exact, and the question is whether a true transfer with that cost exists close to the reported one. For the runs that fail the first check, we solve the arrival condition again at $10^{-13}$ from the reported solution, with the same unknowns as the repair, as a differential correction would do, and accept the run when the corrected transfer reaches the target with a $\Delta v$ within 1 m/s of the value at $10^{-12}$. A run that fails both checks is counted as not verified, and it is ranked below every verified run in all the statistics of this work. After the campaign, the best transfer of every run was also integrated again with an independent code, in which the equations of motion and the targets are written separately from the optimisation code, and the cheapest transfers of this work (Sect.~\ref{sec:literature}) were also integrated with another integrator and in extended precision, with differences of at most 0.002 m/s in $\Delta v$ (Sect.~S2 of the supplementary material).

Besides the best transfer, each run produces a front of solutions in the plane of flight time and $\Delta v$. For every algorithm, the evaluations are grouped into bins of 2.5 days of flight time, and each bin keeps its best point. At the end of the run, the best point of each bin with $\Delta v$ below the reference value $\Delta v_{\rm ref}$ defined below is propagated again at $10^{-12}$ and kept when it reaches the target within 1 km (for the LLO, also with a radial velocity below 1 m/s). This check is less strict than that of the best transfer, which uses two tolerances and the correction described above, but it is the same for all the methods. The verified front is the set of the non-dominated points (shorter flight time or lower $\Delta v$), and its quality is measured by the area between the front and the reference point $(\delta_{\max},\Delta v_{\rm ref})$, given by
\begin{equation}
A=\sum_{k=1}^{n}\left(t_{k+1}-t_k\right)\left(\Delta v_{\rm ref}-\Delta v_k\right),\qquad t_{n+1}=\delta_{\max},
\label{eq:area}
\end{equation}
where $(t_k,\Delta v_k)$, $k=1,\ldots,n$, are the points of the front ordered by flight time, and $\Delta v_{\rm ref}$ is 4100 m/s for the LLO and 4000 m/s for the DRO problems. The area, in m/s\,$\times$\,days, is the two-dimensional hypervolume of the front: it grows when the front is lower and when it covers more flight times.
\section{The FADE algorithm}\label{sec:fade}

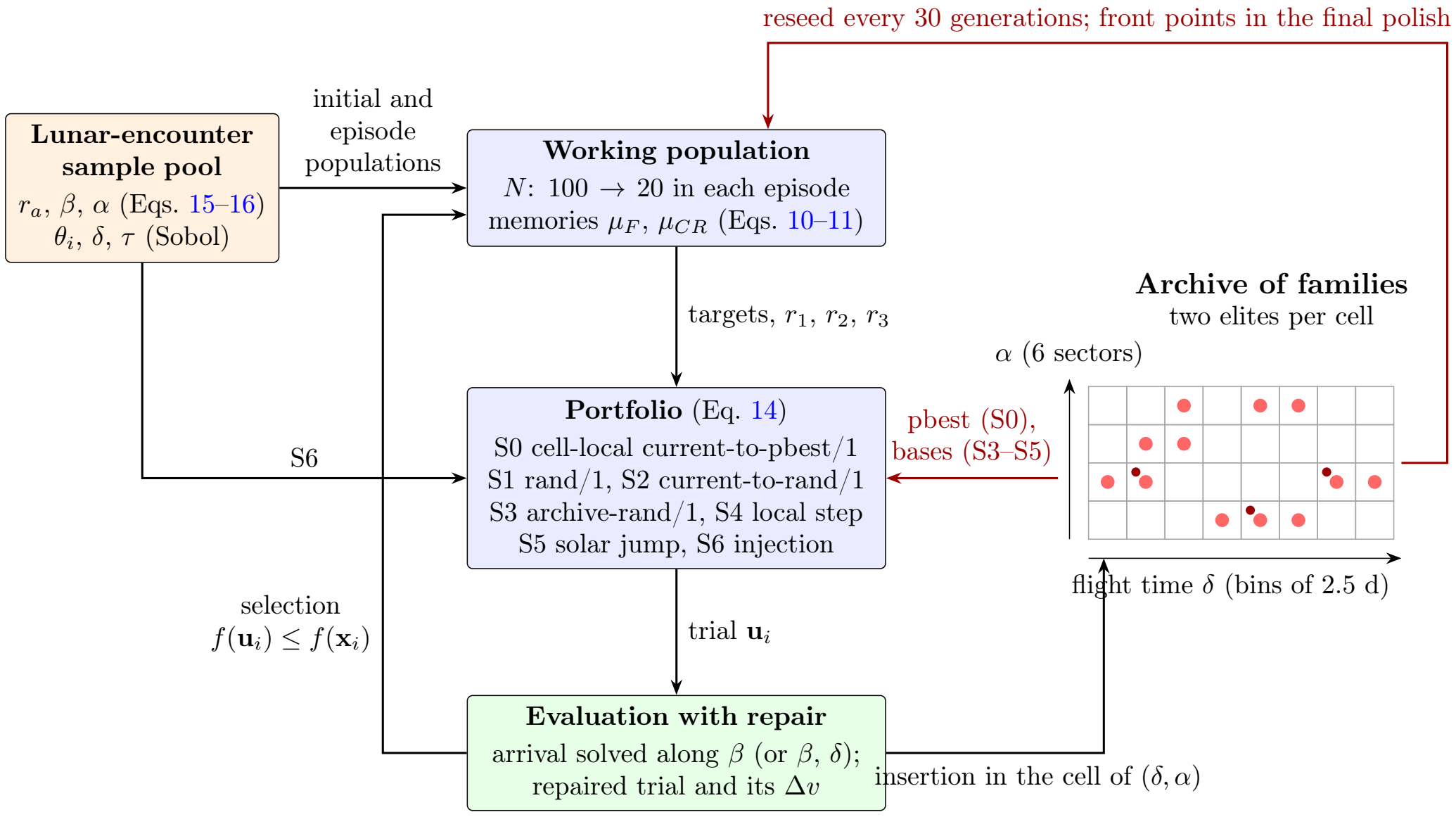
\begin{figure}[tbp]
\centering
\resizebox{\textwidth}{!}{%
\begin{tikzpicture}[>={Stealth[length=2mm]}, font=\footnotesize,
  box/.style={draw, rounded corners=2pt, align=center, inner sep=4pt, fill=#1},
  box/.default=white, lab/.style={font=\footnotesize, align=center}]
  \node[box=orange!12, text width=3.3cm] (pool) at (0,0) {\textbf{Lunar-encounter sample pool}\\[2pt] $r_a$, $\beta$, $\alpha$ (Eqs.~\ref{eq:betara}--\ref{eq:alphaenc})\\ $\theta_i$, $\delta$, $\tau$ (Sobol)};
  \node[box=blue!8, text width=5.2cm] (pop) at (7.0,0) {\textbf{Working population}\\[2pt] $N$: $100\rightarrow20$ in each episode\\ memories $\mu_F$, $\mu_{CR}$ (Eqs.~\ref{eq:fcr}--\ref{eq:memory})};
  \node[box=blue!8, text width=5.2cm] (port) at (7.0,-3.8) {\textbf{Portfolio} (Eq.~\ref{eq:pm})\\[2pt] S0 cell-local current-to-pbest/1\\ S1 rand/1, S2 current-to-rand/1\\ S3 archive-rand/1, S4 local step\\ S5 solar jump, S6 injection};
  \node[box=green!10, text width=5.2cm] (eval) at (7.0,-7.4) {\textbf{Evaluation with repair}\\[2pt] arrival solved along $\beta$ (or $\beta$, $\delta$);\\ repaired trial and its $\Delta v$};
  \begin{scope}[shift={(12.4,-4.6)}]
    \foreach \i in {0,...,7} {\foreach \j in {0,...,3} {\draw[gray!70] (\i*0.5,\j*0.5) rectangle ++(0.5,0.5);}}
    \foreach \i/\j in {0/1,1/1,1/2,2/2,3/0,4/0,4/3,5/3,6/1,7/1,2/3,5/0}
      {\fill[red!60] (\i*0.5+0.25,\j*0.5+0.25) circle (0.09);}
    \foreach \i/\j in {1/1,4/0,6/1} {\fill[red!60!black] (\i*0.5+0.12,\j*0.5+0.38) circle (0.06);}
    \draw[->] (0,-0.25) -- (4.1,-0.25);
    \node[lab, anchor=north east] at (4.1,-0.3) {flight time $\delta$ (bins of 2.5 d)};
    \draw[->] (-0.25,0) -- (-0.25,2.1);
    \node[lab, anchor=south] at (-0.25,2.1) {$\alpha$ (6 sectors)};
    \node[font=\small\bfseries] at (2.4,3.35) {Archive of families};
    \node[lab] at (2.4,2.9) {two elites per cell};
  \end{scope}
  \draw[->, thick] (pool.east) -- node[lab, above] {initial and\\episode\\populations} (pop.west);
  \draw[->, thick] (pool.south) |- node[lab, pos=0.75, above] {S6} (port.west);
  \draw[->, thick] (pop) -- node[lab, right] {targets, $r_1$, $r_2$, $r_3$} (port);
  \draw[->, thick] (port) -- node[lab, right] {trial $\mathbf{u}_i$} (eval);
  \draw[->, thick] (eval.west) -- ++(-1.1,0) |- node[lab, pos=0.12, left] {selection\\$f(\mathbf{u}_i)\le f(\mathbf{x}_i)$} ([yshift=-0.35cm]pop.west);
  \draw[->, thick] (eval.east) -| node[lab, pos=0.35, below] {insertion in the cell of $(\delta,\alpha)$} (12.6,-4.85);
  \draw[->, thick, red!60!black] (12.0,-3.8) -- node[lab, above] {pbest (S0),\\bases (S3--S5)} (port.east);
  \draw[->, thick, red!60!black] (16.5,-3.6) -- (17.1,-3.6) |- node[lab, pos=0.75, above] {reseed every 30 generations; front points in the final polish} (8.2,1.9) -- ([xshift=1.2cm]pop.north);
\end{tikzpicture}%
}
\caption{Scheme of FADE. The working population evolves with an adaptive DE whose trial vectors are built by a portfolio of strategies S0--S6; every trial is evaluated with the repair of the arrival condition (Sect.~\ref{sec:llo}) and offered to the archive, a grid of cells over the flight time and the departure angle that keeps the two best transfers of each cell. The strategies S0, S3, S4 and S5 take their base or guide vectors from the archive, and S6 injects the next point of the lunar-encounter sample pool, which also gives the initial population of each episode.}
\label{fig:fade}
\end{figure}

In this section, we describe FADE (Family-Archive Differential Evolution), the metaheuristic proposed in this work. The starting point is the structure of the solution space of the problems of Sect.~\ref{sec:problems}. \citet{topputo2013optimal} sampled the LLO problem with about $4.7\times10^{7}$ first guesses and, after their optimisation by direct transcription and multiple shooting and the continuation of the solutions in flight time, obtained about $5\times10^{5}$ locally optimal transfers, which form families: within a family, the transfers change continuously with the flight time, and different families correspond to different geometries (number of revolutions around the Earth before the lunar encounter, interior or exterior path, number of lunar flybys). A differential evolution (DE) with a single population \citep{storn1997differential} tends to converge to one family, the first one whose basin captures the population, which is not necessarily the cheapest, and the information about the other families is lost when the population contracts. FADE keeps candidate families apart in an archive and improves them side by side, and it starts the search from points that already meet the Moon. It uses ideas of the methods that keep several solutions during the search (Sect.~\ref{sec:intro}), and it differs from them in four points: i) the archive does not replace the population, as in MAP-Elites, but gives base and guide vectors to an adaptive DE with its own population; ii) the cells are defined by two physical quantities of the transfer, the flight time and the departure angle; iii) the episodes restart the population but keep the archive, so that a restart does not lose the families already found; and iv) the repair of the arrival and the lunar-encounter sample pool come from the dynamics of the problem. Figure~\ref{fig:fade} summarises the algorithm, and Table~\ref{tab:fadeparams} gives its parameters; the pseudocode and the details needed to program it again are given in Sect.~S3 of the supplementary material.

\subsection{Archive of families}\label{sec:archive}

The archive is a grid of cells over two physical descriptors of a transfer: the flight time $\delta$, in bins of 2.5 days, and the departure angle $\alpha$, in six sectors of $60^\circ$. The LLO and DRO-55/70/85 problems have $40\times6=240$ cells, and the two problems with flight times of up to 200 days have 480 cells. Each cell keeps its two best transfers, the elites. The size of the cells and the number of elites were fixed in the first design round and were not tuned; other choices are tested in Sect.~\ref{sec:ablation}. Two transfers of the same family with similar flight times fall in the same cell or in neighbouring cells, while families that leave the LEO at different angles, as is the case for transfers with different numbers of revolutions around the Earth, fall in different cells. The cells separate the transfers only approximately: one family can occupy neighbouring cells, and one cell can hold transfers of more than one family, for example two families that leave the LEO at similar angles and with similar flight times but follow different paths near the Moon. For this reason, the content of a cell is a candidate family, not necessarily a family. A new point enters a cell when it is better than the worst elite of the cell; when it is a near-duplicate of an elite (normalised root-mean-square distance below $10^{-3}$), it can only replace that elite, so that a cell does not hold two copies of the same transfer. The archive follows the idea of the quality-diversity archives of evolutionary computation, such as MAP-Elites \citep{mouret2015illuminating}, with descriptors chosen from the physics of the problem. An elite is called useful when its value is within 500 m/s of the best value of the archive, so that the penalised points are not used as base vectors.

\subsection{Adaptive differential evolution}\label{sec:core}

The archive is fed by a working population of $N$ individuals, which evolves with an adaptive DE. For each target vector $\mathbf{x}_i$, a trial vector $\mathbf{u}_i$ is built by one of the strategies of Sect.~\ref{sec:portfolio}, evaluated, and offered to the archive; $\mathbf{u}_i$ replaces $\mathbf{x}_i$ when $f(\mathbf{u}_i)\le f(\mathbf{x}_i)$. Since the evaluation repairs the trial (Sect.~\ref{sec:llo}), the vector that enters the population and the archive is the repaired one. The mutation factor $F_i$ and the crossover rate $CR_i$ of each trial are drawn as in SHADE \citep{tanabe2013success}, from a memory of $H=6$ pairs $(\mu_{F,r},\mu_{CR,r})$, initialised at 0.5,
\begin{equation}
F_i\sim\mathcal{C}(\mu_{F,r},0.1),\qquad CR_i\sim\mathcal{N}(\mu_{CR,r},0.1),
\label{eq:fcr}
\end{equation}
where $r$ is a random slot of the memory, $\mathcal{C}$ is the Cauchy distribution ($F_i$ is drawn again when it is not positive and truncated at 1) and $\mathcal{N}$ is the normal distribution ($CR_i$ is clipped to $[0,1]$). At the end of each generation, one slot of the memory, in turn, receives the weighted Lehmer mean of the successful $F_k$ and the weighted mean of the successful $CR_k$,
\begin{equation}
\mu_F=\frac{\sum_k w_kF_k^2}{\sum_k w_kF_k},\qquad \mu_{CR}=\sum_k w_kCR_k,
\label{eq:memory}
\end{equation}
where the sums run over the trials that improved their targets in the generation, and the weights $w_k$ are proportional to the improvements of $f$. The size of the population decreases linearly with the number of evaluations, from 100 to 20 \citep{tanabe2014improving}, and the worst individuals are removed.

\subsection{Portfolio of strategies}\label{sec:portfolio}

Each trial is built by one of seven strategies, chosen at random with probabilities that track the success of each strategy. The strategies are: i) S0, a cell-local current-to-pbest/1 with binomial crossover, given by
\begin{equation}
\mathbf{v}_i=\mathbf{x}_i+F_i\left(\mathbf{x}_{\rm pbest}-\mathbf{x}_i\right)+F_i\left(\mathbf{x}_{r_1}-\mathbf{x}_{r_2}\right),
\label{eq:s0}
\end{equation}
where $\mathbf{x}_{\rm pbest}$ is drawn among the best 20\% of the elites of the cells within one bin of flight time of the target, so that the information is passed along the family, $\mathbf{x}_{r_1}$ is a random individual and $\mathbf{x}_{r_2}$ is a random individual or, with probability 0.5, a random useful elite, in the manner of the external archive of JADE \citep{zhang2009jade}; ii) S1, the classical DE/rand/1/bin \citep{storn1997differential}; iii) S2, DE/current-to-rand/1, without crossover; iv) S3, an archive-rand/1/bin, in which the base vector is a random useful elite and the difference vector comes from the population, which moves the search between families; v) S4, a multi-scale local step, in which a vector drawn among the best 20\% of all the elites receives, on the coordinates chosen by the crossover, Gaussian steps with a standard deviation of $10^{-5+3u}$ times the width of the bounds ($u$ uniform in $[0,1]$), which refines a family down to its minimum; vi) S5, a solar-symmetry jump, in which a random useful elite receives Gaussian steps of $10^{-3}$ times the width of the bounds and its solar phase is shifted by $\pi$; and vii) S6, which takes the next point of the sample pool of Sect.~\ref{sec:generator} as trial. The strategy S5 exploits a near symmetry of the solar perturbation. When the solar terms of Eq.~(\ref{eq:omega4}) are expanded in powers of $r/\rho$, where $r$ is the distance of the spacecraft to the Earth--Moon barycentre, the term of first order cancels the indirect term, and the leading term left is the solar tide, given by
\begin{equation}
\Omega_{\rm tide}=\frac{m_S\,r^2}{2\rho^3}\left(3\cos^2\psi-1\right),
\label{eq:tide}
\end{equation}
where $\psi$ is the angle between the position of the spacecraft and the direction of the Sun. A half turn of the Sun changes $\psi$ into $\psi+\pi$ and leaves $\cos^2\psi$ unchanged, so that the tide is the same for the solar phases $\theta$ and $\theta+\pi$; the first term that changes sign is smaller than the tide by a factor of the order of $r/\rho$, 0.26\% at the distance of the Moon and below 1\% at the largest distances reached by the transfers of this work. The families of transfers therefore come in pairs with initial solar phases $\theta_i$ and $\theta_i+\pi$: 52 of the 66 runs of this work that found LLO transfers below 3765 m/s end with $\theta_i$ between 2.3 and 2.7 rad or between 5.4 and 5.8 rad (Sect.~\ref{sec:literature}).

A trial counts as a success of its strategy when it improves its target or enters the archive. At the end of each generation, the probability $p_k$ of each strategy is updated by probability matching,
\begin{equation}
p_k\leftarrow0.8\,p_k+0.2\,\frac{q_k}{\sum_j q_j},\qquad q_k=\frac{s_k+0.01}{n_k},
\label{eq:pm}
\end{equation}
where $s_k$ and $n_k$ are the numbers of successes and of trials of the strategy in the generation; the probabilities are then bounded below by 0.05 and normalised. All the strategies start with equal probabilities, except S6, which starts at zero and enters with the minimum probability after the first generation, so that the use of the sample pool during the search is decided by its success. The bounds are handled by wrapping the periodic variables and by placing the other variables halfway between the violated bound and the target vector. The memories of Eq.~(\ref{eq:memory}) learn from the successful trials of all the strategies.

\subsection{Lunar-encounter sample pool}\label{sec:generator}

The initial population, the new populations of the episodes (Sect.~\ref{sec:episodes}) and the injections of S6 are taken in order from a sample pool of $2^{14}$ points per seed, built from the two-body dynamics of the departure. In the cheapest transfers of the problems of this work, the departure ellipse has its apogee close to the lunar distance and meets the Moon on its first passage or after a few revolutions. The pool reproduces this geometry. The apogee radius $r_a$ of the departure ellipse is drawn log-uniformly between 0.95 and 1.15 DU, and the speed ratio follows from the energy equation of the two-body problem, given by
\begin{equation}
\beta=\sqrt{\frac{2r_a}{r_0+r_a}}.
\label{eq:betara}
\end{equation}
The pool is the same for all the problems and uses the radius of the LEO of 167 km in Eq.~(\ref{eq:betara}).\footnote{For the LEO of 200 km, the same values of $\beta$ give apogees about 0.5\% larger.}
With probability 0.8, the departure angle is
\begin{equation}
\alpha=\alpha_{\rm enc}(\beta)+k\,P(r_a)+\epsilon,
\label{eq:alphaenc}
\end{equation}
where $\alpha_{\rm enc}(\beta)$ is the departure angle that places the first encounter of the two-body ellipse with the lunar orbit at the Moon, $P(r_a)$ is the period of the ellipse (in normalised units, the rotating frame turns by $P$ radians during one revolution), $k=0$, 1, 2 or 3 is the number of phasing revolutions, drawn with probabilities 0.4, 0.3, 0.2 and 0.1, and $\epsilon$ is a Gaussian offset with a standard deviation of 0.15 rad; otherwise, $\alpha$ is uniform.\footnote{For $r_a\le1$ DU, the encounter is the passage at apogee, at the true anomaly $\nu=\pi$ and half a period after the departure; for $r_a>1$ DU, it is the outbound crossing of the circle of radius 1 DU, at the true anomaly and time given by Kepler's equation. In both cases, $\alpha_{\rm enc}=t_{\rm enc}-\nu_{\rm enc}$, since the Moon is fixed on the $x$ axis of the rotating frame.} The solar phase $\theta_i$, the flight time $\delta$ and, for the DROs of the CR3BP, the phase $\tau$, are taken from a scrambled Sobol sequence \citep{virtanen2020scipy}. The pool contains no information about the Sun or about the target orbit; it only encodes that the transfer should meet the Moon. All the competitors start from the first rows of the same pool (Sect.~\ref{sec:competitors}).

\subsection{Episodes, reseeding and final polish}\label{sec:episodes}

The budget is divided into episodes of 50\,000 evaluations that share the archive. At the start of each episode, the population is drawn again from the sample pool, and the memories of Eq.~(\ref{eq:memory}), the probabilities of the strategies and the reduction of the population are reset; the episodes are restarts that keep everything that was learned about the families. Within an episode, every 30 generations the worst quarter of the population is replaced by random useful elites, so that the population keeps covering several families. The last 10\% of the budget is devoted to polishing the front: the population becomes the points of the front of the archive (the best elite of each bin of flight time that is lower than every elite of the shorter flight times), completed with the best elites, and only S0 is used, without injection, reseeding or adaptation of the probabilities.

\begin{table}[tbp]
\centering
\caption{Parameters of FADE used in all the problems.}\label{tab:fadeparams}
\small
\resizebox{\textwidth}{!}{\begin{tabular}{lll}
\toprule
Component & Parameter & Value \\
\midrule
Archive & flight-time bin width & 2.5 days \\
 & departure-angle sectors & 6 \\
 & elites per cell & 2 \\
 & near-duplicate radius (normalised RMS) & $10^{-3}$ \\
 & useful-elite span (m/s above the archive best) & 500 \\
DE core & initial and final population size & 100, 20 \\
 & memory size $H$ (initial $\mu_F$, $\mu_{CR}$) & 6 (0.5, 0.5) \\
 & $F$ and $CR$ samples & Cauchy($\mu_F$, 0.1), normal($\mu_{CR}$, 0.1) \\
 & memories updated by & all strategies \\
 & $p$-best fraction (S0, S4) & 0.2 \\
 & neighbouring flight-time bins of S0 & $\pm$1 \\
Portfolio & strategies & S0--S6 (S6 = injection) \\
 & smoothing, probability floor & 0.8, 0.05 \\
Restarts & episodes & budget / 50\,000 \\
 & reseed period, fraction & 30 generations, 0.25 \\
Polish & final fraction of the budget & 0.1 \\
 & initial population of the polish & front, then top elites \\
Pool & sample pool & lunar encounter \\
\bottomrule
\end{tabular}}
\end{table}
\section{Numerical experiments}\label{sec:experiments}

In this section, we describe the competitors, the budget of the runs, the measures of performance and the statistical tests, and we explain how the options of FADE were chosen.

\subsection{Competitors}\label{sec:competitors}

We compare FADE with nine methods (Table~\ref{tab:competitors}). The first two are adaptive DEs that are widely used as reference in evolutionary computation: L-SHADE \citep{tanabe2014improving}, which adds the linear reduction of the population to the success-history adaptation of SHADE, and jSO \citep{brest2017single}, a variant of L-SHADE with parameter schedules that depend on the fraction of the budget. Both are used with their original parameters, which were not tuned for the transfer problems; a test of the size of their initial population, with half and twice the original size, does not change the conclusions of this work (Sect.~S4 of the supplementary material). The third is MP-AIDEA \citep{di2020adaptive}, the multi-population adaptive inflationary DE, a descendant of the inflationary DE of \citet{vasile2011inflationary} developed for space trajectory design, used with the settings of its paper and with the local search done by the SLSQP method of SciPy \citep{virtanen2020scipy}. The last six are the DE methods of the Julia package BlackBoxOptim \citep{feldt_blackboxoptim}, version 0.6.12: the adaptive DE/rand/1/bin and the classical DE/rand/1/bin and DE/rand/2/bin, each one with and without the radius limitation of the parents (RL), with a population of 50 and the default parameters of the package. We included them because, in the comparison of optimisation methods for two-impulse transfers in the bicircular model of \citet{carita2026comparison}, the DE/rand/1/bin and the adaptive DE/rand/1/bin of BlackBoxOptim, both with the radius limitation, had the best overall performance; the formulations and budgets of the two studies are different, and the results are not compared between them. The implementations of the methods are described in Sect.~S4 of the supplementary material.

All the methods start from the same lunar-encounter sample pool of Sect.~\ref{sec:generator}: the initial populations of jSO, L-SHADE, MP-AIDEA and BlackBoxOptim are the first rows of the pool of the corresponding seed, as many as the size of each population (Table~\ref{tab:competitors}), so that all the methods start from the same sequence of points; FADE also takes points from the pool during the search (S6 and the new episodes), which is part of its design. All the methods use the repaired objectives of Sect.~\ref{sec:problems}. FADE, jSO, L-SHADE and MP-AIDEA keep the repaired point (Lamarckian repair, Sect.~\ref{sec:llo}; MP-AIDEA in its DE steps, not in its local searches) and wrap the periodic angles; BlackBoxOptim receives the repaired value of the objective, but its population keeps the original point (Baldwinian repair), and it uses its own bound handling; for these reasons, the results of BlackBoxOptim in this work are indicative. The early-stopping criteria of BlackBoxOptim were disabled, so that every run uses the whole budget, except the guard against iterations without evaluations, which only acts when the population has collapsed onto a single point and no new point can be generated.

\begin{table}[tbp]
\centering
\caption{Methods compared in this work. $d$: number of decision variables; LPSR: linear population size reduction.}\label{tab:competitors}
\footnotesize
\begin{tabular}{p{3.4cm}p{3.2cm}p{5.6cm}}
\toprule
Method & Population & Settings \\
\midrule
FADE (this work) & 100 $\rightarrow$ 20 per episode & Table~\ref{tab:fadeparams} \\
jSO \citep{brest2017single} & $\mathrm{round}(25\ln d\,\sqrt{d})$, LPSR to 4 & $H=5$, $p$ from 0.25 to 0.125 \\
L-SHADE \citep{tanabe2014improving} & $18d$, LPSR to 4 & $H=6$, archive $2.6N$, $p=0.11$ \\
MP-AIDEA \citep{di2020adaptive} & 4 populations of $d$ & $\rho_{\rm A}=0.2$, $\delta_{\rm A}=0.1$ ($\rho$ and $\delta_{\rm global}$ in \citet{di2020adaptive}), local search SLSQP \\
BlackBoxOptim, 6 DEs & 50 & adaptive DE/rand/1/bin, DE/rand/1/bin, DE/rand/2/bin, each with and without RL \\
\bottomrule
\end{tabular}
\end{table}

\subsection{Budget and runs}\label{sec:budget}

Each method was run 48 times on each problem, with the seeds 1 to 48, and with a budget of 400\,000 evaluations per run; for FADE, this budget gives eight episodes. The final campaign comprises 2880 runs of the ten methods and 1440 runs of a reduced ablation of FADE (Sect.~\ref{sec:ablation}), about $1.2\times10^{4}$ hours of single-core run time on shared machines, with several runs at a time, two thirds of them for MP-AIDEA, whose evaluations are the slowest (Sect.~\ref{sec:cost}). All the runs used the same version of the code, fixed before the campaign, and every run is deterministic: the same task gives the same result, bit for bit, on the different processors used. The effect of the budget on the LLO (FADE, jSO and L-SHADE with 50\,000, 100\,000, 200\,000 and 400\,000 evaluations), the complete ablation of FADE with 50\,000 evaluations (Sect.~S6 of the supplementary material), the time per run on a dedicated machine (Sect.~\ref{sec:cost}) and the tests made after the campaign (Sects.~\ref{sec:llo} and \ref{sec:ablation}; Sect.~S4) use the same code; the options added for these tests are off by default, so that the runs of the campaign are reproduced bit for bit (Sect.~S2 of the supplementary material).

\subsection{Measures and statistics}\label{sec:stats}

The main measure is the verified $\Delta v$ of each run (Sect.~\ref{sec:verification}); a run that is not verified is ranked below every verified run of the same problem. The second measure is the area under the verified front, Eq.~(\ref{eq:area}), which shows how well a run covers the range of flight times; the methods compared here are single-objective, and the front is collected in the same way for all of them. For FADE, however, the front is not only a by-product of the search: its archive uses the same bins of 2.5 days, and the last 10\% of its budget polishes the front (Sect.~\ref{sec:episodes}), so that this measure favours FADE in part by design. The area also depends on the width of the bins and on $\Delta v_{\rm ref}$, and we repeated its comparisons with bins of 5 days and with $\Delta v_{\rm ref}$ lowered by 100 m/s (Sect.~\ref{sec:overall}). For the two problems with published optima, we also count the runs that reach the reference: a verified $\Delta v$ not exceeding the 3769.3 m/s of \citet{topputo2013optimal} in the LLO (to the rounding of the published value), and a verified $\Delta v$ within 1\% of the minimum of \citet{wang2025mechanism}, 3127.5 m/s in our units, in the DRO 2:1 problem.

The methods are compared in three ways. The Friedman mean ranks \citep{friedman1937use} summarise the comparison over all the problems: in each of the 288 blocks (six problems and 48 seeds), the methods are ranked from 1 (best) to 10, and the ranks are averaged over the blocks. For each problem, FADE is compared with each method by the paired differences of the runs with the same seed, which start from the same sample pool, with the Wilcoxon signed-rank test \citep{wilcoxon1945individual}; the $p$-values are corrected with the method of \citet{holm1979simple} over the 54 comparisons (nine methods and six problems) of each measure, and a difference is reported as detected when the corrected $p$-value is below 0.05. In the Wilcoxon test, the pairs with zero difference are removed, as in the original test, and equal absolute differences receive their mean rank. The runs that are not verified are given a $\Delta v$ of $10^{5}$ m/s, which ranks them below every verified run: a pair in which only one run is not verified counts against that run, and a pair in which both are not verified has zero difference. In the comparisons between methods, no pair has zero difference, and every test uses the 48 pairs; in the ablations (Sect.~\ref{sec:ablation}), zero differences occur mainly between configurations that differ only in the polish of the front and share the run up to the last 10\% of the budget, and some of these tests use only 10 of the 48 pairs. The counts of runs that reach the literature references are compared with the exact McNemar test \citep{mcnemar1947note}, also paired by seed. In the text, we report the median of the paired differences, which, unlike the difference of the medians, preserves the pairing of the runs, with its 95\% confidence interval from a bootstrap of the seeds (10\,000 resamples), and the fraction of the seeds in which FADE is better, a simple measure of the size of the effect; the intervals of the fractions of runs that reach a reference are those of the exact method of \citet{clopper1934use}.

\subsection{How the design of FADE was chosen}\label{sec:design}

The options of FADE were chosen in a sequence of rounds on three training problems that are not used in the results: the LLO with flight times of up to 50 days and the transfers to the DROs with $d_x$ of 40 and 47 thousand km, with up to 100 days. The candidate designs were compared on these problems with 48 seeds and budgets of 50\,000 and 100\,000 evaluations, with the same statistics of Sect.~\ref{sec:stats}. During the design, the test problems of Table~\ref{tab:problems} (without the P-DRO 2:1 problem, added later) were used twice, to check that the gains on the training problems carried over to them, and the second check was followed by a last round on the training problems; the last options to be chosen, the episodes and the start of the polish phase, were fixed on the training problems, before the final campaign. The P-DRO 2:1 problem is therefore the only test problem that was not seen during the design, and its results (Sect.~\ref{sec:overall}) are the fairest test of FADE on a new problem. Section~S5 of the supplementary material summarises the rounds.
\section{Results}\label{sec:results}

In this section, we present the results of the final campaign: the comparison of the ten methods on the six problems, the fronts of solutions and the convergence, the comparison with the transfers published for the LLO and DRO 2:1 problems, the role of each mechanism of FADE, the effect of the budget and the computational cost.

\subsection{Comparison of the methods}\label{sec:overall}

\begin{figure}[tbp]
\centering
\includegraphics[width=\textwidth]{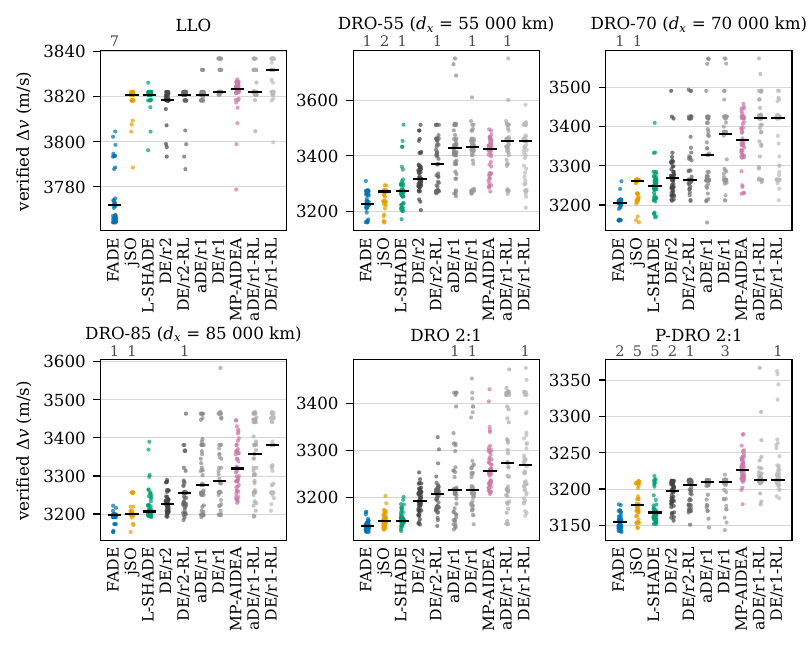}
\caption{Verified $\Delta v$ of the 48 runs of each method in each problem, with 400\,000 evaluations per run. Each point is a run, and the horizontal bar is the median; the numbers above the columns are the runs that were not verified, which are not shown. The DEs of BlackBoxOptim are DE/r1 and DE/r2 (DE/rand/1/bin and DE/rand/2/bin) and aDE/r1 (adaptive DE/rand/1/bin); RL: with radius limitation.}
\label{fig:dv}
\end{figure}

Figure~\ref{fig:dv} shows the verified $\Delta v$ of every run, and Table~\ref{tab:results} gives the medians, the interquartile ranges, the best values and the median areas under the verified fronts. FADE has the lowest median $\Delta v$ in all six problems. In the LLO, its median is 3771.8 m/s, while the other nine methods have medians between 3818.5 and 3831.9 m/s; four of them (jSO, L-SHADE, and the adaptive DE/rand/1/bin and the DE/rand/2/bin with RL of BlackBoxOptim) have the same median, 3820.9 m/s, which indicates that at least half of their runs end in the same local minimum. In the five DRO problems, the medians of FADE are lower than those of jSO and L-SHADE by 2.7 to 56.5 m/s, and lower than those of MP-AIDEA and of the DEs of BlackBoxOptim by 28.9 to 228.8 m/s. In the P-DRO 2:1 problem, the only test problem not seen during the design of FADE (Sect.~\ref{sec:design}), the median of FADE is 3154.4 m/s, against 3178.5 m/s for jSO and 3167.8 m/s for L-SHADE, the same behaviour as in the problems seen during the design.

\begin{table}[tbp]
\centering
\caption{Results of the final campaign (48 runs per method and problem, 400\,000 evaluations). The runs that were not verified count as the worst in the medians and quartiles; their number is given as a superscript.}\label{tab:results}
\resizebox{\textwidth}{!}{\begin{tabular}{lrrrrrr}
\toprule
Method & LLO & DRO-55 & DRO-70 & DRO-85 & DRO 2:1 & P-DRO 2:1 \\
\midrule
\multicolumn{7}{l}{\emph{Median of the verified $\Delta v$ (m/s); superscript: runs not verified}} \\
FADE & 3771.8$^{7}$ & 3224.9$^{1}$ & 3205.7$^{1}$ & 3196.4$^{1}$ & 3138.5 & 3154.4$^{2}$ \\
jSO & 3820.9 & 3271.4$^{2}$ & 3262.2$^{1}$ & 3199.2$^{1}$ & 3149.5 & 3178.5$^{5}$ \\
L-SHADE & 3820.9 & 3272.0$^{1}$ & 3248.4 & 3206.6 & 3150.0 & 3167.8$^{5}$ \\
MP-AIDEA & 3823.6 & 3423.5 & 3365.5 & 3319.4 & 3255.6 & 3226.6 \\
BBO adaptive DE/rand/1/bin, RL & 3822.1 & 3453.7$^{1}$ & 3421.4 & 3357.5 & 3273.8 & 3212.6 \\
BBO adaptive DE/rand/1/bin & 3820.9 & 3427.0 & 3327.7 & 3276.1 & 3215.2$^{1}$ & 3209.2 \\
BBO DE/rand/1/bin & 3822.1 & 3432.3$^{1}$ & 3381.5 & 3287.4 & 3216.0$^{1}$ & 3209.3$^{3}$ \\
BBO DE/rand/1/bin, RL & 3831.9 & 3453.7 & 3421.0 & 3381.2 & 3269.2$^{1}$ & 3213.0$^{1}$ \\
BBO DE/rand/2/bin & 3818.5 & 3317.3 & 3268.4 & 3225.3 & 3192.9 & 3197.6$^{2}$ \\
BBO DE/rand/2/bin, RL & 3820.9 & 3369.8$^{1}$ & 3264.7 & 3255.1$^{1}$ & 3208.1 & 3205.0$^{1}$ \\
\midrule
\multicolumn{7}{l}{\emph{Interquartile range of the verified $\Delta v$ (m/s)}} \\
FADE & 3765.5--3793.7 & 3221.3--3263.8 & 3198.6--3212.0 & 3193.7--3198.0 & 3131.5--3143.3 & 3146.8--3159.9 \\
jSO & 3818.3--3821.1 & 3234.5--3274.1 & 3216.2--3264.3 & 3198.4--3206.3 & 3142.7--3156.6 & 3168.4--3208.0 \\
L-SHADE & 3820.9--3822.1 & 3247.4--3296.2 & 3219.4--3264.4 & 3198.4--3235.0 & 3146.5--3159.7 & 3160.9--3204.1 \\
MP-AIDEA & 3821.9--3825.0 & 3336.5--3443.3 & 3333.4--3422.3 & 3275.1--3364.7 & 3230.1--3286.0 & 3215.4--3240.1 \\
BBO adaptive DE/rand/1/bin, RL & 3821.2--3831.9 & 3420.8--3492.7 & 3379.2--3428.3 & 3261.2--3442.6 & 3214.6--3418.6 & 3210.7--3215.7 \\
BBO adaptive DE/rand/1/bin & 3820.9--3822.1 & 3377.0--3464.8 & 3262.7--3420.4 & 3243.0--3381.2 & 3169.4--3258.9 & 3205.5--3210.8 \\
BBO DE/rand/1/bin & 3822.1--3831.9 & 3348.7--3453.8 & 3264.3--3425.3 & 3234.1--3381.4 & 3190.5--3263.2 & 3206.7--3212.6 \\
BBO DE/rand/1/bin, RL & 3822.1--3836.9 & 3334.9--3482.5 & 3265.3--3425.3 & 3271.2--3451.9 & 3223.8--3348.4 & 3210.8--3230.0 \\
BBO DE/rand/2/bin & 3818.4--3819.2 & 3296.0--3358.7 & 3243.7--3292.6 & 3209.8--3237.4 & 3174.9--3211.9 & 3183.1--3208.0 \\
BBO DE/rand/2/bin, RL & 3818.4--3822.1 & 3274.7--3453.8 & 3258.0--3385.5 & 3225.7--3277.4 & 3179.2--3217.1 & 3177.9--3211.4 \\
\midrule
\multicolumn{7}{l}{\emph{Best verified $\Delta v$ (m/s)}} \\
FADE & 3764.1 & 3160.4 & 3160.8 & 3152.8 & 3126.3 & 3141.0 \\
jSO & 3788.5 & 3159.9 & 3156.3 & 3152.9 & 3131.4 & 3146.5 \\
L-SHADE & 3796.2 & 3171.8 & 3168.5 & 3191.7 & 3128.4 & 3151.9 \\
MP-AIDEA & 3778.8 & 3271.2 & 3228.6 & 3229.4 & 3207.2 & 3179.2 \\
BBO adaptive DE/rand/1/bin, RL & 3804.6 & 3263.1 & 3258.1 & 3193.6 & 3142.6 & 3178.9 \\
BBO adaptive DE/rand/1/bin & 3818.3 & 3254.4 & 3155.5 & 3191.7 & 3131.5 & 3147.2 \\
BBO DE/rand/1/bin & 3820.9 & 3264.1 & 3211.8 & 3196.4 & 3142.7 & 3143.6 \\
BBO DE/rand/1/bin, RL & 3799.7 & 3213.0 & 3212.2 & 3208.6 & 3161.0 & 3187.3 \\
BBO DE/rand/2/bin & 3793.4 & 3204.7 & 3210.9 & 3193.2 & 3142.1 & 3156.6 \\
BBO DE/rand/2/bin, RL & 3787.8 & 3264.9 & 3210.4 & 3184.3 & 3139.2 & 3151.1 \\
\midrule
\multicolumn{7}{l}{\emph{Median area under the verified front ($10^3$ m/s\,$\times$\,days)}} \\
FADE & 23.1 & 53.4 & 55.1 & 56.5 & 138.0 & 133.0 \\
jSO & 21.5 & 53.6 & 54.4 & 56.4 & 136.5 & 128.6 \\
L-SHADE & 21.4 & 50.7 & 52.2 & 54.7 & 133.9 & 129.8 \\
MP-AIDEA & 21.3 & 41.7 & 43.8 & 45.0 & 115.2 & 122.5 \\
BBO adaptive DE/rand/1/bin, RL & 21.3 & 39.3 & 42.2 & 44.1 & 110.9 & 123.8 \\
BBO adaptive DE/rand/1/bin & 21.3 & 40.8 & 45.1 & 49.3 & 121.8 & 126.0 \\
BBO DE/rand/1/bin & 21.2 & 41.4 & 44.4 & 47.2 & 124.4 & 126.7 \\
BBO DE/rand/1/bin, RL & 21.2 & 40.2 & 42.4 & 44.7 & 113.1 & 122.6 \\
BBO DE/rand/2/bin & 21.4 & 47.8 & 51.8 & 53.7 & 127.1 & 127.6 \\
BBO DE/rand/2/bin, RL & 21.4 & 43.3 & 47.2 & 52.8 & 126.8 & 127.1 \\
\bottomrule
\end{tabular}}
\end{table}

The paired comparison of the runs with the same seed (Table~\ref{tab:pairs}) leads to the same conclusion. The $\Delta v$ of FADE is lower than that of each of the nine methods in each of the six problems, and the difference is detected in all 54 comparisons. The smallest differences are with jSO, $-2.8$ m/s in the DRO-85 problem (95\% interval from $-7.4$ to $-1.3$ m/s) and $-9.3$ m/s in the DRO 2:1 problem ($-15.1$ to $-5.8$ m/s), and with L-SHADE, $-12.9$ m/s in the DRO 2:1 problem ($-17.9$ to $-7.3$ m/s); in the LLO, the difference with jSO is $-48.1$ m/s ($-51.8$ to $-35.4$ m/s), and in the P-DRO 2:1 problem the differences with jSO and L-SHADE are $-22.8$ m/s ($-35.6$ to $-12.2$ m/s) and $-15.9$ m/s ($-25.0$ to $-10.0$ m/s). With MP-AIDEA and with the DEs of BlackBoxOptim, the differences are between $-33.5$ and $-216.0$ m/s. In the 54 comparisons, FADE is better in 69\% to 100\% of the seeds. In the Friedman ranks over the 288 blocks, FADE has a mean rank of 1.82 in $\Delta v$, followed by jSO (3.35), L-SHADE (3.73) and the DE/rand/2/bin of BlackBoxOptim (4.55); MP-AIDEA and the DE/rand/1/bin variants with radius limitation rank last (7.67--7.89). The area under the front gives the same order at the top (FADE 1.43, jSO 2.45, L-SHADE 3.99). The area of FADE is larger, with the difference detected, in 50 of the 54 comparisons; against jSO, in the four DRO problems with targets of the CR3BP, no difference is detected (Holm-corrected $p$-values of 0.10--0.39), and in the DRO-55 problem the median of the paired differences favours jSO. In these problems, the median fronts of jSO and FADE are close at the short flight times, and the differences at the long ones, where the cheapest transfers lie, have little effect on the area (Sect.~\ref{sec:fronts}). These results do not depend on the choices made in the area: with bins of 5 days or with $\Delta v_{\rm ref}$ lowered by 100 m/s, the area of FADE is again larger, with the difference detected, in 50 of the 54 comparisons, and the four exceptions are the same.

\begin{table}[tbp]
\centering
\caption{Paired comparison of FADE with each method: median of the differences FADE $-$ method between the runs with the same seed, for the verified $\Delta v$ (negative: FADE better) and the area under the verified front (positive: FADE better). Bold: difference detected by the Wilcoxon signed-rank test with Holm correction over the 54 comparisons of each measure ($p<0.05$). Rank: Friedman mean rank over the 288 blocks (ten methods).}\label{tab:pairs}
\resizebox{\textwidth}{!}{\begin{tabular}{lrrrrrrr}
\toprule
FADE $-$ method & LLO & DRO-55 & DRO-70 & DRO-85 & DRO 2:1 & P-DRO 2:1 & Rank \\
\midrule
\multicolumn{8}{l}{\emph{$\Delta v$ (m/s); FADE rank 1.82}} \\
jSO & \textbf{$-$48.1} & \textbf{$-$19.5} & \textbf{$-$51.2} & \textbf{$-$2.8} & \textbf{$-$9.3} & \textbf{$-$22.8} & 3.35 \\
L-SHADE & \textbf{$-$49.0} & \textbf{$-$41.7} & \textbf{$-$49.6} & \textbf{$-$13.6} & \textbf{$-$12.9} & \textbf{$-$15.9} & 3.73 \\
MP-AIDEA & \textbf{$-$52.4} & \textbf{$-$180.0} & \textbf{$-$184.1} & \textbf{$-$125.0} & \textbf{$-$116.1} & \textbf{$-$69.3} & 7.67 \\
BBO adaptive DE/rand/1/bin, RL & \textbf{$-$52.3} & \textbf{$-$209.1} & \textbf{$-$216.0} & \textbf{$-$166.7} & \textbf{$-$133.1} & \textbf{$-$61.3} & 7.68 \\
BBO adaptive DE/rand/1/bin & \textbf{$-$48.5} & \textbf{$-$195.4} & \textbf{$-$116.7} & \textbf{$-$77.3} & \textbf{$-$72.6} & \textbf{$-$54.8} & 6.04 \\
BBO DE/rand/1/bin & \textbf{$-$51.2} & \textbf{$-$198.2} & \textbf{$-$148.9} & \textbf{$-$97.9} & \textbf{$-$79.3} & \textbf{$-$52.6} & 6.83 \\
BBO DE/rand/1/bin, RL & \textbf{$-$54.7} & \textbf{$-$199.2} & \textbf{$-$212.2} & \textbf{$-$184.9} & \textbf{$-$123.2} & \textbf{$-$64.4} & 7.89 \\
BBO DE/rand/2/bin & \textbf{$-$46.3} & \textbf{$-$84.8} & \textbf{$-$59.5} & \textbf{$-$33.5} & \textbf{$-$57.0} & \textbf{$-$38.6} & 4.55 \\
BBO DE/rand/2/bin, RL & \textbf{$-$47.6} & \textbf{$-$146.4} & \textbf{$-$70.1} & \textbf{$-$57.6} & \textbf{$-$66.3} & \textbf{$-$38.6} & 5.44 \\
\midrule
\multicolumn{8}{l}{\emph{Area under the verified front ($10^3$ m/s\,$\times$\,days); FADE rank 1.43}} \\
jSO & \textbf{+1.53} & $-$0.49 & +0.36 & +0.06 & +1.82 & \textbf{+4.67} & 2.45 \\
L-SHADE & \textbf{+1.66} & \textbf{+2.92} & \textbf{+2.82} & \textbf{+1.71} & \textbf{+3.62} & \textbf{+3.11} & 3.99 \\
MP-AIDEA & \textbf{+1.83} & \textbf{+11.42} & \textbf{+11.26} & \textbf{+11.30} & \textbf{+23.20} & \textbf{+10.35} & 7.73 \\
BBO adaptive DE/rand/1/bin, RL & \textbf{+1.90} & \textbf{+13.44} & \textbf{+12.34} & \textbf{+12.00} & \textbf{+27.25} & \textbf{+9.25} & 8.18 \\
BBO adaptive DE/rand/1/bin & \textbf{+1.74} & \textbf{+12.39} & \textbf{+8.89} & \textbf{+6.83} & \textbf{+16.77} & \textbf{+6.75} & 6.49 \\
BBO DE/rand/1/bin & \textbf{+1.86} & \textbf{+11.81} & \textbf{+10.51} & \textbf{+8.29} & \textbf{+14.54} & \textbf{+6.25} & 6.67 \\
BBO DE/rand/1/bin, RL & \textbf{+1.92} & \textbf{+12.42} & \textbf{+12.00} & \textbf{+11.41} & \textbf{+26.86} & \textbf{+10.79} & 8.11 \\
BBO DE/rand/2/bin & \textbf{+1.64} & \textbf{+4.71} & \textbf{+3.09} & \textbf{+2.43} & \textbf{+10.16} & \textbf{+5.12} & 4.58 \\
BBO DE/rand/2/bin, RL & \textbf{+1.59} & \textbf{+8.30} & \textbf{+7.32} & \textbf{+3.86} & \textbf{+10.85} & \textbf{+5.76} & 5.37 \\
\bottomrule
\end{tabular}}
\end{table}

In the LLO, 21 of the 48 runs of FADE reach the cheapest transfer of \citet{topputo2013optimal}, 3769.3 m/s (95\% interval of the fraction from 29\% to 59\%), and none of the 432 runs of the other methods does (exact McNemar test, $p=9.5\times10^{-7}$ against each method). In the DRO 2:1 problem, 45 runs of FADE are within 1\% of the minimum of \citet{wang2025mechanism} (from 83\% to 99\% of the runs), compared with 38 for jSO ($p=0.065$), 35 for L-SHADE ($p=0.006$), at most 9 for the DEs of BlackBoxOptim and none for MP-AIDEA ($p<10^{-10}$).

The verification removes few runs, and the conclusions above do not depend on it: if the runs that are not verified were accepted with their $\Delta v$ at $10^{-12}$, FADE would still have the lowest median in the six problems, the 54 differences of $\Delta v$ would still be detected (largest Holm-corrected $p$-value 0.025), and 27 runs of FADE would reach the reference in the LLO. The independent integration of the best transfers (Sect.~\ref{sec:verification}) confirms 4215 of the 4222 verified transfers of the final campaign, with $\Delta v$ within 0.44 m/s of the verified value; of the other seven, three arrive 1.1--2.1 km from the target, an effect of the sensitivity of these transfers, and four dip less than 1 km below the minimum altitude between two steps of the integrator; counting these four as not verified leaves the 54 differences of $\Delta v$ detected (Sect.~S2 of the supplementary material). The seven runs of FADE that are not verified in the LLO are transfers with flight time at the limit of 100 days and $\Delta v$ between 3766.6 and 3769.6 m/s, whose periselene moves beyond 100 days in the propagation at $10^{-13}$; they are counted as failures, which makes the comparison conservative for FADE. In the LLO and P-DRO 2:1 problems, the DE/rand/1/bin variants of BlackBoxOptim ended 18 to 48 of their 48 runs before the budget because their populations collapsed onto a single point (Sect.~\ref{sec:competitors}); this reflects the convergence of the algorithm, not a lack of evaluations, since a collapsed DE population cannot generate new points.

\subsection{Fronts and convergence}\label{sec:fronts}

\begin{figure}[tbp]
\centering
\includegraphics[width=\textwidth]{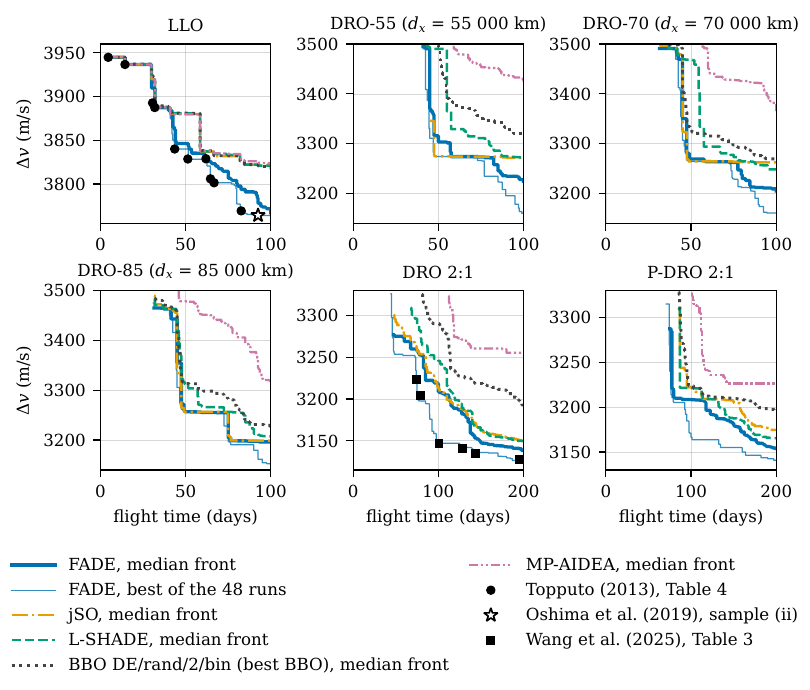}
\caption{Median attainment fronts of the verified transfers in the plane of flight time and $\Delta v$ (for each flight time, the median over the 48 runs of the lowest verified $\Delta v$ with flight time up to that value), for FADE (thick solid), jSO (dash-dot), L-SHADE (dashed), the DE/rand/2/bin of BlackBoxOptim (dotted) and MP-AIDEA (dash-dot-dot). The thin solid line is the best front of the 48 runs of FADE. Symbols: the sample Pareto-efficient transfers of \citet[Table 4]{topputo2013optimal} (circles), the sample (ii) of \citet{oshima2019low} (star) and the transfers of \citet[Table 3]{wang2025mechanism} (squares), converted to the units of this work.}
\label{fig:fronts}
\end{figure}

Figure~\ref{fig:fronts} shows the median attainment fronts of FADE, jSO, L-SHADE, the best DE of BlackBoxOptim and MP-AIDEA: for each flight time $t$, the lowest verified $\Delta v$ with flight time up to $t$ in each run, and the median over the 48 runs. The thin blue line is the best front of the 48 runs of FADE, and the symbols are the transfers published by \citet{topputo2013optimal}, \citet{oshima2019low} and \citet{wang2025mechanism}, the latter converted to our units (Sect.~\ref{sec:dro}). In the LLO, the median fronts of all the methods pass close to the transfers of \citet{topputo2013optimal} up to 32 days, except the one at 30.6 days. At longer flight times, the median fronts of the competitors stay at about 3880 m/s up to 58 days, at 3832--3838 m/s up to about 90 days and at 3818--3824 m/s at 100 days, while that of FADE is lower from 43 days on and descends to 3767 m/s at 100 days. With flight times up to 0.1 day longer than the published ones, which are rounded to 0.1 day, the best front of FADE passes within 1 m/s of eight of the ten transfers of \citet{topputo2013optimal}, 4.3 m/s below the one at 61.9 days and through the sample (ii) of \citet{oshima2019low} at 92.5 days; only the transfer at 30.6 days is not reached, by 16.2 m/s. In the DRO 2:1 problem, the best front of FADE is 1.2--6.3 m/s below three of the six transfers of \citet{wang2025mechanism} (74.2, 79.1 and 195.1 days, in our units) and 0.5--3.9 m/s above the other three. In the DRO-55 and DRO-70 problems, the median fronts of FADE and jSO are close to each other up to about 60 days, and that of FADE is lower at the longer flight times; in the DRO-85 problem, the two median fronts nearly coincide from 40 days on (3196.4 and 3199.2 m/s at 100 days).

\begin{figure}[tbp]
\centering
\includegraphics[width=\textwidth]{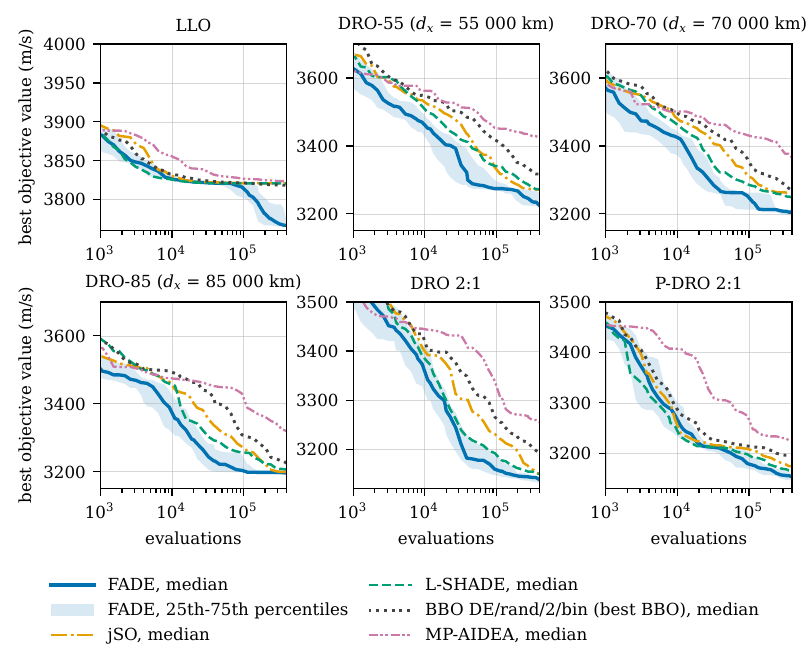}
\caption{Median over the 48 runs of the best value of the objective against the number of evaluations (logarithmic scale), for FADE (solid; the shaded band covers the 25th to 75th percentiles), jSO (dash-dot), L-SHADE (dashed), the DE/rand/2/bin of BlackBoxOptim (dotted) and MP-AIDEA (dash-dot-dot). The values are those of the search, before the verification.}
\label{fig:conv}
\end{figure}

Figure~\ref{fig:conv} shows the median, over the 48 runs, of the best value of the objective against the number of evaluations. In the four DRO problems with targets of the CR3BP, the median of FADE is the lowest from the first few thousand evaluations onwards. In the five DRO problems, it reaches the final median of jSO after 95\,000--195\,000 evaluations, that is, with 24--49\% of the budget, and the final median of L-SHADE after 79\,000--233\,000. In the LLO, FADE, jSO, L-SHADE and the DE/rand/2/bin of BlackBoxOptim reach the level of about 3820 m/s with about $2\times10^{4}$ evaluations; the median of FADE goes below this level after about $8\times10^{4}$ evaluations, while those of the other methods stay there until the end of the budget. This is the behaviour for which FADE was designed: a DE with a single population converges to one family and stays there, while the archive of FADE keeps the families, and the strategies that take their vectors from it move the search between them.

\subsection{Comparison with the published transfers}\label{sec:literature}

The two problems with published optima allow a comparison with the methods used in the literature for these transfers, which combine a systematic sampling with gradient-based optimisation. \citet{topputo2013optimal} sampled the LLO problem with about $4.7\times10^{7}$ first guesses, optimised them by direct transcription and multiple shooting, continued the solutions in flight time, and obtained about $5\times10^{5}$ optimal solutions, whose cheapest member with flight time up to 100 days costs 3769.3 m/s at 82.6 days (solution (x) of that work, which our independent integration of its initial state reproduces with 3769.36 m/s). \citet{oshima2019low}, with the same model and constants and flight times up to 200 days, sampled about $9.3\times10^{7}$ initial conditions ($373\times500\times500$ in $\alpha$, $\beta$ and the solar phase), optimised those that met conditions on the departure impulse and the energy, and found cheaper transfers, among them the sample (ii), with 3764.2 m/s at 92.5 days.

\begin{figure}[tbp]
\centering
\includegraphics[width=\textwidth]{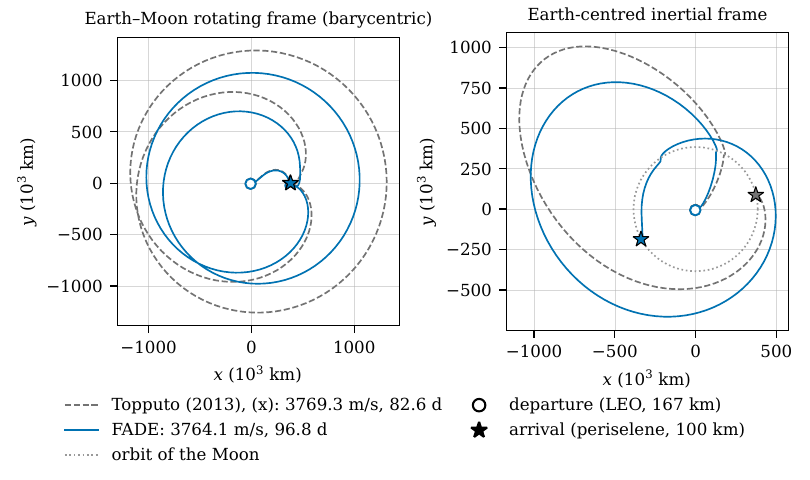}
\caption{Cheapest LLO transfer of FADE (solid, seed 23) and the solution (x) of \citet{topputo2013optimal} (dashed), in the Earth--Moon rotating frame (left, barycentric) and in the Earth-centred inertial frame (right). Circles: departure from the LEO of 167 km; stars: arrival at the periselene of the lunar orbit of 100 km; both markers have the colour of their transfer. The dotted circle is the orbit of the Moon, and the filled dots are the Earth (black) and the Moon (grey).}
\label{fig:llo}
\end{figure}

In the final campaign, 66 runs of FADE and of its ablations found LLO transfers below 3765 m/s, 9 of them with the complete design. The independent integration of Sect.~\ref{sec:verification} confirms all of them, with $\Delta v$ between 3763.89 and 3764.99 m/s, within 0.001 m/s of the values of the runs, flight times between 91.7 and 97.2 days, and periselene altitudes between 99.98 and 100.53 km. FADE finds, in 21 of its 48 runs, transfers at or below the cheapest transfer of \citet{topputo2013optimal}, and its best front passes through the sample (ii) of \citet{oshima2019low}, the cheapest of their tabulated transfers with flight time up to 100 days (Sect.~\ref{sec:fronts}), with $4\times10^{5}$ evaluations per run (5 to $9\times10^{6}$ propagations); the grid searches used $10^{7}$--$10^{8}$ first guesses, which are not the same unit, and they had a different aim, to map all the families over the whole range of flight times. Table~\ref{tab:states} gives the initial states of the cheapest transfers, and Fig.~\ref{fig:llo} compares the cheapest transfer of the complete FADE with the solution (x) of \citet{topputo2013optimal}. Both leave the LEO with almost the same impulse (3133.7 and 3133.8 m/s), close to the escape speed ($\beta=1.4021$), and reach maximum distances from the Earth of $1.1\times10^{6}$ km (FADE) and $1.3\times10^{6}$ km (Topputo); the transfer of FADE is 14 days longer and arrives at the Moon with a lower relative speed, which reduces the insertion impulse from 635.6 to 630.4 m/s. Of these 66 runs, 52 end in transfers with initial solar phases between 2.3 and 2.7 rad or between 5.4 and 5.8 rad, two groups that differ by about $\pi$; this is the near symmetry of the solar tide used by the strategy S5 (Sect.~\ref{sec:portfolio}).

\begin{table}[tbp]
\centering
\caption{Initial states of the cheapest transfers (independent integration, Sect.~\ref{sec:literature}): departure angle $\alpha$, speed ratio $\beta$, initial solar phase $\theta_i$, flight time $\delta$ and impulses (m/s). The solution (x) of \citet{topputo2013optimal} is the cheapest of that work with flight time up to 100 days, integrated with the same code from its initial state. ``Direct'': the first lunar encounter occurs on the translunar segment, without phasing revolutions around the Earth. The values are rounded; the decision vectors needed to reproduce the transfers of this work are given with 16 significant digits in Table~S4 of the supplementary material.}\label{tab:states}
\resizebox{\textwidth}{!}{\begin{tabular}{llrrrrrrrr}
\toprule
Problem & Solution & Seed & $\alpha$ (rad) & $\beta$ & $\theta_i$ (rad) & $\delta$ (d) & $\Delta v_1$ & $\Delta v_2$ & $\Delta v$ \\
\midrule
LLO & Topputo (2013), (x) & -- & 4.214064 & 1.40207677 & 6.220068 & 82.66 & 3133.78 & 635.58 & 3769.36 \\
LLO & FADE & 23 & 4.189829 & 1.40206933 & 5.596259 & 96.79 & 3133.72 & 630.38 & 3764.10 \\
LLO & FADE, without injection & 27 & 4.218876 & 1.40206741 & 5.626892 & 97.12 & 3133.71 & 630.18 & 3763.89 \\
DRO 2:1 & FADE & 6 & 5.855586 & 1.40145703 & 0.159400 & 186.59 & 3121.09 & 5.17 & 3126.26 \\
DRO 2:1 & FADE (direct) & 39 & 4.220064 & 1.40201500 & 3.126814 & 199.91 & 3125.43 & 1.48 & 3126.90 \\
DRO 2:1 & FADE, without injection & 11 & 6.216928 & 1.40121329 & 3.671131 & 188.19 & 3119.20 & 6.26 & 3125.45 \\
\bottomrule
\end{tabular}}
\end{table}

\begin{figure}[tbp]
\centering
\includegraphics[width=\textwidth]{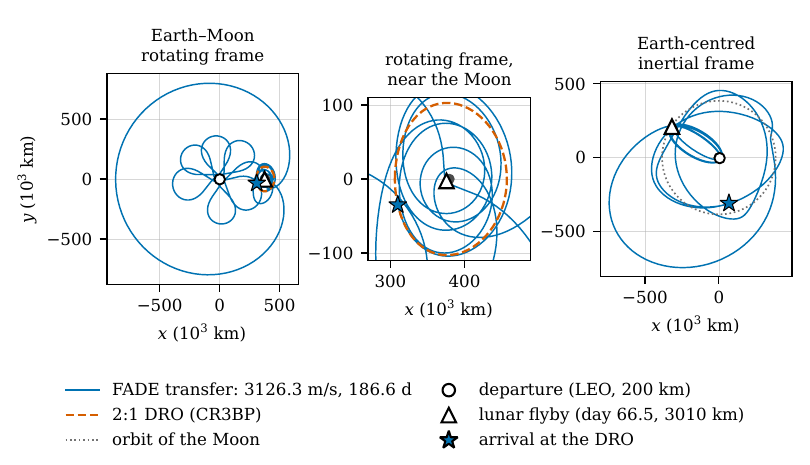}
\caption{Cheapest DRO 2:1 transfer of FADE (seed 6; 3126.26 m/s, 186.6 days) in the Earth--Moon rotating frame (left), near the Moon (centre) and in the Earth-centred inertial frame (right). The dashed curve is the 2:1 DRO of the CR3BP. Circle: departure from the LEO of 200 km; triangle: lunar flyby; star: arrival at the DRO. The dotted circle is the orbit of the Moon, and the filled dots are the Earth (black) and the Moon (grey).}
\label{fig:drob}
\end{figure}

For the DRO 2:1 problem, \citet{wang2025mechanism} combined a grid of about $6.5\times10^{7}$ forward segments from the LEO ($360\times500\times360$ in $\alpha$, $\Delta v_1$ and the solar phase) with a grid of about $6.5\times10^{9}$ backward segments from the DRO, matched them on a circle around the Moon and corrected the matched pairs by multiple shooting with analytical derivatives. Their search kept only the departures with $\Delta v_1$ between 3.116 and 3.216 km/s in our units (3.12 and 3.22 km/s in theirs), apogees beyond 2 DU in the second or fourth quadrant of the frame that rotates with the Sun and the Earth--Moon barycentre, and direct translunar segments (typically shorter than 11 days), and it rejected perigee altitudes below 100 km, periselene altitudes below 50 km and insertion impulses above 0.1 km/s. Their minimum is 3127.5 m/s at 195.1 days in our units; 45 runs of FADE end within 1\% of it (Sect.~\ref{sec:overall}), and 13 runs of FADE and its ablations found transfers below it (10 distinct transfers, since runs of different configurations with the same seed can end in the same transfer), confirmed by the independent integration ($\Delta v$ identical to 0.01 m/s, arrival within 0.62 km of the DRO) and within the limits that Wang et al. imposed on the perigee and periselene altitudes and on the insertion impulse. The differences are small: these runs end between 3125.45 and 3127.45 m/s, 0.05 to 2.05 m/s below the published minimum, and, given the small differences between the two models (mass parameter) and between the convergence criteria of the two works, we regard FADE as reaching, not improving, the published minimum. Three of the 13 runs end in transfers with a direct translunar segment (two distinct transfers), as in the search of \citet{wang2025mechanism}, with the cheapest at 3126.27 m/s; the other ten end in transfers that make phasing revolutions around the Earth before the first lunar encounter, a class that their search excluded, with the cheapest at 3125.45 m/s; three of these ten runs (two distinct transfers) also leave the LEO with $\Delta v_1$ below the lower limit of their grid. Figure~\ref{fig:drob} shows the cheapest transfer of the complete FADE (3126.26 m/s, 186.6 days), which belongs to the second class: after the departure, with the first apogee at 0.94 DU, the spacecraft makes six phasing revolutions around the Earth, in which the apogee rises to about 1 DU, and passes by the Moon on day 66.5 at an altitude of 3010 km; the flyby raises its apogee to 2.2 DU, and the transfer ends 120 days later with an insertion impulse of 5.2 m/s.

\subsection{Role of the mechanisms}\label{sec:ablation}

Table~\ref{tab:ablation400} gives the effect of removing or changing each of six mechanisms of FADE, with 400\,000 evaluations in the LLO and the four DRO problems with targets of the CR3BP; the complete ablation, with 14 modified configurations and 50\,000 evaluations, is in Table~S3 of the supplementary material. The archive of families is the main mechanism: without it (a single cell with two elites), the median of the paired differences of $\Delta v$ is 35.6--84.3 m/s and the area is lower in all five problems, all differences being detected. The classes of the best transfers of the LLO show what the archive changes. We classify each transfer by the number of perigees before its first passage within 0.17 DU of the Moon (about 65\,000 km, close to the radius of its sphere of influence) and by whether it goes beyond 1.2 DU from the Earth (exterior) or not (interior). The 48 best transfers of FADE are all exterior, with zero, one or two perigees before the encounter; those of FADE without the archive fall in seven classes, 16 of them interior, and those of jSO in five classes, 31 of them interior. The common local minimum of the competitors, 3820.9 m/s, is an interior transfer with four perigees before the encounter. Without the archive, the search ends more often in interior families, which are more expensive, as expected if the archive acts by keeping groups of transfers apart. The lunar-encounter pool and the injection of its points act mainly on the front: with a uniform pool, the area is lower in four problems and $\Delta v$ is higher in the DRO-55 and DRO-70 problems (by 23.2 and 20.4 m/s); without injection, the area is lower in four problems and no difference of $\Delta v$ is detected. Restricting the memories to the strategies S0, S1 and S3 and changing or removing the final polish have no detected effect with 400\,000 evaluations. With 50\,000 evaluations (Table~S3), the archive is again the main mechanism (+14.4 to +172.6 m/s without it), and the uniform pool raises the median paired difference of $\Delta v$ in the four DRO problems (+24.5 to +50.6 m/s): in these problems, the lunar-encounter pool matters more when the budget is small. The other effects detected with this budget are on the area, except that removing the polish lowers $\Delta v$ by 0.2 and 0.3 m/s in the DRO-55 and DRO-70 problems (Sect.~S6 of the supplementary material).

The ablation removes mechanisms from FADE, but it does not show whether the restarts and the archive would give the same gain in another DE. To separate them, we ran two versions of jSO and FADE with a single episode in the LLO and DRO 2:1 problems, with 48 runs and 400\,000 evaluations (Table~\ref{tab:restarts}). In version A, jSO is run in episodes of 50\,000 evaluations, as FADE: each episode starts from the next points of the sample pool, and the memories, the external archive and the reduction of the population start again. Version B adds to A the archive of families of FADE: every trial is offered to the archive, the pbest donors are drawn among the elites of the cells of nearby flight times, as in S0, and, from the second episode on, half of the new population is made of elites of distinct cells. B does not have the portfolio of strategies, the injection of pool points, the reseeding within the episodes or the polish of the front. The restarts alone do not explain the gain of FADE: the median paired difference A $-$ jSO is $-0.1$ m/s in the LLO (not detected) and $+12.0$ m/s in the DRO 2:1 problem (detected), probably because an episode of 50\,000 evaluations converges less than a run of jSO with the whole budget. The archive improves the restarted jSO in both problems: B $-$ A is $-2.8$ m/s in the LLO and $-18.1$ m/s in the DRO 2:1 problem (both detected), and four runs of B reach the reference in the LLO, against none of A and jSO. In the DRO 2:1 problem, B comes close to FADE (FADE $-$ B is $-4.0$ m/s, not detected), but in the LLO FADE remains lower by 32.7 m/s in the median, in 77\% of the seeds. This difference is not detected after the Holm correction because the seven runs of FADE that are not verified count as the worst; with these runs at their $\Delta v$ at $10^{-12}$, as in Sect.~\ref{sec:overall}, it is $-37.1$ m/s (95\% interval from $-46.0$ to $-31.4$ m/s), FADE is better in 90\% of the seeds, and the difference is detected. The area under the front of FADE is also larger than those of A and B in the LLO, by $1.2\times10^{3}$ and $1.0\times10^{3}$ m/s\,$\times$\,days (both detected). The archive is therefore the part of FADE that also helps another DE, but in the LLO it is not enough when it is used only for the pbest donors and the new populations, and the remaining difference comes from what B does not share with FADE (the portfolio of strategies, the injection, the reseeding, the polish and the adaptive core), which we did not separate further. FADE with one episode of 400\,000 evaluations differs from FADE by $-0.4$ m/s in the LLO and $-1.7$ m/s in the DRO 2:1 problem (FADE $-$ one episode, not detected), and 21 of its runs reach the reference in the LLO, as those of FADE. The episodes have no detected effect with this budget, but an agreement within $\pm5$ m/s is not shown either, since the 95\% interval of the median difference goes from $-13.8$ to $+0.5$ m/s in the LLO and from $-8.1$ to $+1.7$ m/s in the DRO 2:1 problem; we kept the episodes chosen in the design rounds, since removing them gives no detected gain.

We also ran FADE in the LLO with four other archives, with 48 runs and 400\,000 evaluations each: one and four elites per cell, a finer grid (bins of 1.25 days and sectors of $30^\circ$) and a coarser grid (5 days and $90^\circ$). With one or four elites and with the finer grid, the medians of $\Delta v$ are 3771.0, 3766.5 and 3772.8 m/s, against 3771.8 m/s for FADE, the medians of the paired differences are between $-0.5$ and $+0.5$ m/s, and no difference of $\Delta v$ or of the area is detected; 23, 30 and 18 of their runs reach the reference, against 21 for FADE, and these differences are not detected either (McNemar test, $p\geq0.12$). The coarser grid is worse: its median is 3794.2 m/s, 14 of its runs reach the reference, and the area under its front is lower than that of FADE by $3.2\times10^{2}$ m/s\,$\times$\,days in the median of the paired differences (detected). The difference of $\Delta v$ with the coarser grid, $-10.0$ m/s for FADE, is not detected after the Holm correction, because eight runs of the coarser grid and seven of FADE are not verified; with these runs at their $\Delta v$ at $10^{-12}$, FADE is better than the coarser grid by 3.9 m/s and than the finer grid by 2.3 m/s, both differences being detected. The results therefore change little when the cells are made smaller or the number of elites is changed, and become worse when the cells are made larger, probably because a large cell holds transfers of more than one family and keeps only two of them.

\begin{table}[tbp]
\centering
\caption{Reduced ablation with 400\,000 evaluations: median of the paired differences (modified FADE) $-$ (FADE), for the verified $\Delta v$ (positive: the original mechanism helps) and for the area under the verified front (negative: the original mechanism helps). Bold: detected with Holm correction over the six ablations of each problem and measure ($p<0.05$).}\label{tab:ablation400}
\resizebox{\textwidth}{!}{\begin{tabular}{lrrrrr}
\toprule
Configuration & LLO & DRO-55 & DRO-70 & DRO-85 & DRO 2:1 \\
\midrule
\multicolumn{6}{l}{\emph{$\Delta v$ (m/s)}} \\
without the family archive & \textbf{+35.6} & \textbf{+84.3} & \textbf{+59.2} & \textbf{+58.5} & \textbf{+65.3} \\
uniform sample pool & +11.4 & \textbf{+23.2} & \textbf{+20.4} & +1.6 & +0.3 \\
without injection & +3.9 & +10.7 & +4.4 & +0.6 & $-$1.4 \\
memories from S0, S1, S3 only & $-$0.1 & +6.0 & +0.0 & $-$0.2 & +0.6 \\
polish without the front & +0.0 & +0.0 & +0.0 & +0.0 & +0.0 \\
without polish & $-$0.0 & +0.0 & $-$0.0 & +0.0 & $-$0.0 \\
\midrule
\multicolumn{6}{l}{\emph{Area under the verified front ($10^3$ m/s\,$\times$\,days)}} \\
without the family archive & \textbf{$-$1.52} & \textbf{$-$9.04} & \textbf{$-$8.47} & \textbf{$-$7.48} & \textbf{$-$18.23} \\
uniform sample pool & \textbf{$-$0.66} & \textbf{$-$1.36} & \textbf{$-$1.26} & $-$0.15 & \textbf{$-$4.69} \\
without injection & \textbf{$-$0.39} & \textbf{$-$1.05} & \textbf{$-$0.88} & $-$0.09 & \textbf{$-$1.25} \\
memories from S0, S1, S3 only & $-$0.12 & $-$0.72 & $-$0.12 & $-$0.06 & $-$1.06 \\
polish without the front & $-$0.00 & $-$0.00 & $-$0.00 & $-$0.00 & $-$0.02 \\
without polish & +0.00 & $-$0.00 & $-$0.00 & +0.00 & +0.00 \\
\bottomrule
\end{tabular}}
\end{table}

\begin{table}[tbp]
\centering
\caption{Restarts and archive of families in jSO (48 runs per method and problem, 400\,000 evaluations): median of the verified $\Delta v$ (m/s; superscript: runs not verified), runs that reach the cheapest transfer of \citet{topputo2013optimal} in the LLO (Ref.) and runs within 1\% of the minimum of \citet{wang2025mechanism} in the DRO 2:1 problem (1\,\%), and median of the paired differences FADE $-$ method (negative: FADE better). A: jSO in episodes of 50\,000 evaluations, each starting from new points of the sample pool; B: A with the archive of families of FADE. The runs of jSO and FADE are those of the final campaign. Bold: detected by the Wilcoxon signed-rank test with Holm correction over the 12 paired comparisons of $\Delta v$ made with these runs ($p<0.05$). \textsuperscript{a}From Table~\ref{tab:pairs}.}\label{tab:restarts}
\resizebox{\textwidth}{!}{\begin{tabular}{lrrrrrr}
\toprule
 & \multicolumn{3}{c}{LLO} & \multicolumn{3}{c}{DRO 2:1} \\
\cmidrule(lr){2-4}\cmidrule(lr){5-7}
Method & Median & Ref. & FADE $-$ method & Median & 1\,\% & FADE $-$ method \\
\midrule
jSO & 3820.9 & 0 & \textbf{$-$48.1}\textsuperscript{a} & 3149.5 & 38 & \textbf{$-$9.3}\textsuperscript{a} \\
jSO with restarts (A) & 3819.6 & 0 & \textbf{$-$40.9} & 3161.1 & 20 & \textbf{$-$23.0} \\
A with the family archive (B) & 3818.3 & 4 & $-$32.7 & 3143.3 & 40 & $-$4.0 \\
FADE with one episode & 3776.3$^{5}$ & 21 & $-$0.4 & 3140.9 & 45 & $-$1.7 \\
FADE & 3771.8$^{7}$ & 21 & -- & 3138.5 & 45 & -- \\
\bottomrule
\end{tabular}}
\end{table}

\subsection{Effect of the budget}\label{sec:budgeteffect}

\begin{figure}[tbp]
\centering
\includegraphics[width=\textwidth]{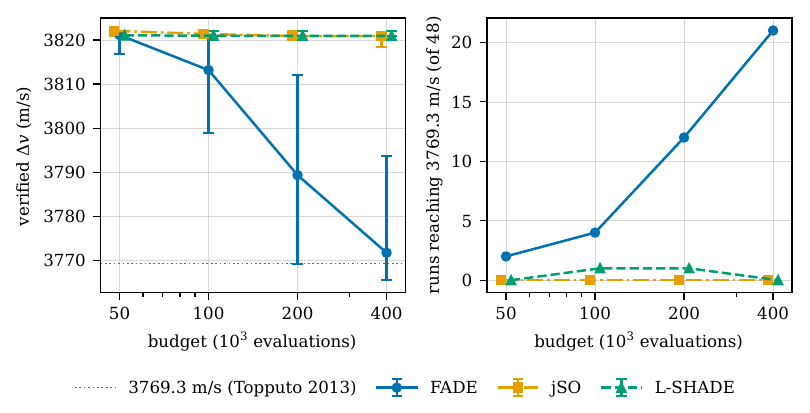}
\caption{Effect of the budget in the LLO problem (48 runs per method and budget). Left: median of the verified $\Delta v$, with bars from the 25th to the 75th percentile; the dotted line is the cheapest transfer of \citet{topputo2013optimal} with flight time up to 100 days. Right: number of runs that reach that transfer. FADE: circles and solid lines; jSO: squares and dash-dot lines; L-SHADE: triangles and dashed lines. The markers of jSO and L-SHADE are shifted slightly to the left and to the right to avoid overlap.}
\label{fig:budget}
\end{figure}

Figure~\ref{fig:budget} and Table~\ref{tab:budget} show the effect of the budget in the LLO, the problem in which the competitors stall at a common local minimum (Sect.~\ref{sec:fronts}). With 50\,000 evaluations, the three methods have about the same median, 3821 m/s, and FADE is better in the paired comparison by only 0.8 m/s against jSO and 0.5 m/s against L-SHADE, although 2 of its runs already reach 3769.3 m/s. With more evaluations, the median of FADE descends to 3813.2, 3789.4 and 3771.8 m/s with 100\,000, 200\,000 and 400\,000 evaluations, and the number of its runs that reach the minimum of \citet{topputo2013optimal} grows from 2 to 4, 12 and 21. The medians of jSO and L-SHADE stay between 3820.9 and 3822.1 m/s at all the budgets, and only one run of L-SHADE, with 100\,000 and with 200\,000 evaluations, reaches that minimum. The paired difference between FADE and jSO grows from $-0.8$ to $-8.2$, $-28.6$ and $-48.1$ m/s, all detected (Holm correction over the eight comparisons of each measure), and the difference in the number of runs that reach the reference is detected from 200\,000 evaluations on (exact McNemar test, $p=5\times10^{-4}$ against jSO). The area under the front of FADE also grows with the budget, from $21.7\times10^{3}$ to $23.1\times10^{3}$ m/s\,$\times$\,days, while those of jSO and L-SHADE stay between 21.3 and $21.5\times10^{3}$. The additional evaluations are useful to FADE and not to the competitors, which spend them in the basin they have already reached. The number of runs of FADE that reach the reference has not levelled off at 400\,000 evaluations (12 with 200\,000 and 21 with 400\,000), so that a larger budget may still increase it. Measured in propagations instead of evaluations, the comparison is the same: with about 2.5 million propagations, FADE with 200\,000 evaluations ($2.6\times10^{6}$ propagations) has a median of 3789.4 m/s, while L-SHADE with 400\,000 evaluations ($2.3\times10^{6}$) and jSO with 200\,000 ($2.6\times10^{6}$) stay at 3820.9 m/s.

\begin{table}[tbp]
\centering
\caption{Effect of the budget in the LLO problem (48 runs per method and budget): median and interquartile range (IQR) of the verified $\Delta v$ (m/s; superscript: runs not verified), best run, runs that reach the cheapest transfer of \citet{topputo2013optimal} (3769.3 m/s) and median area under the verified front (m/s\,$\times$\,days). FADE with 50\,000 evaluations is the complete design of the ablation of Table~S3 of the supplementary material, and the runs with 400\,000 evaluations are those of the final campaign.}\label{tab:budget}
\resizebox{\textwidth}{!}{\begin{tabular}{lrrrrrr}
\toprule
Method & Budget ($10^3$) & Median $\Delta v$ & IQR & Best & Runs $\le$ 3769.3 & Area ($10^3$) \\
\midrule
FADE & 50 & 3821.1 & 3816.8--3821.6 & 3766.4 & 2 & 21.66 \\
 & 100 & 3813.2 & 3799.0--3821.1 & 3764.7 & 4 & 21.92 \\
 & 200 & 3789.4$^{2}$ & 3769.1--3812.1 & 3764.2 & 12 & 22.56 \\
 & 400 & 3771.8$^{7}$ & 3765.5--3793.7 & 3764.1 & 21 & 23.08 \\
\midrule
jSO & 50 & 3822.1 & 3820.9--3822.1 & 3818.3 & 0 & 21.34 \\
 & 100 & 3821.4 & 3820.9--3822.1 & 3776.6 & 0 & 21.44 \\
 & 200 & 3820.9 & 3820.3--3822.1 & 3787.8 & 0 & 21.43 \\
 & 400 & 3820.9 & 3818.3--3821.1 & 3788.5 & 0 & 21.46 \\
\midrule
L-SHADE & 50 & 3821.0 & 3820.9--3822.1 & 3788.3 & 0 & 21.38 \\
 & 100 & 3820.9 & 3820.9--3822.1 & 3764.2 & 1 & 21.33 \\
 & 200 & 3820.9 & 3820.9--3822.1 & 3769.3 & 1 & 21.36 \\
 & 400 & 3820.9 & 3820.9--3822.1 & 3796.2 & 0 & 21.39 \\
\bottomrule
\end{tabular}}
\end{table}

\subsection{Computational cost}\label{sec:cost}

The cost of an evaluation is dominated by the propagations of the repair. The median number of propagations per evaluation is 12.5--14.0 for FADE in the LLO and in the four DRO problems with targets of the CR3BP and 21.8 in the P-DRO 2:1 problem, whose repair solves two conditions; jSO and L-SHADE need a similar number, except L-SHADE in the LLO (5.8), and MP-AIDEA needs 22--38.

Table~\ref{tab:walltime} gives the time per evaluation measured on a dedicated machine (Intel i9-14900K, one run per performance core, eight runs at a time), with 50\,000 evaluations and the seeds 1 to 8 (MP-AIDEA: seed 1 only, and not in the P-DRO 2:1 problem). The time spent by the algorithms outside the evaluations, measured on the sphere function in five dimensions, where an evaluation costs almost nothing, is below 0.5 $\mu$s per evaluation for FADE, jSO, L-SHADE and the DEs of BlackBoxOptim and 29 $\mu$s for MP-AIDEA, while an evaluation of the transfer problems costs 1.4 to 8 ms: the cost of all the methods is that of the propagations. FADE needs 2.5 to 6.3 ms per evaluation, less than jSO and L-SHADE in the LLO, DRO-70 and DRO 2:1 problems and the same as jSO in the P-DRO 2:1 problem, and a run of FADE with 400\,000 evaluations in the LLO is estimated to take about half an hour on one core of this machine (eight times the 221 s of a run with 50\,000; on the shared machines of the campaign, with several runs at a time, it took 0.5 to 1.2 h). MP-AIDEA needs 35 to 65 ms per evaluation, 10 to 21 times more than FADE. Since its algorithm costs only 29 $\mu$s per evaluation, the difference comes from the evaluations of its points: in the same runs, they need 1.5 to 1.6 times more propagations than those of FADE, and each propagation takes 7 to 12 times longer; we did not investigate the reason.

\begin{table}[tbp]
\centering
\caption{Time per evaluation on a dedicated machine (median over 8 runs with 50\,000 evaluations; Intel i9-14900K, one run per performance core). The sphere (five variables) measures the time spent by the algorithm outside the evaluations. \textsuperscript{a}One run per problem; not run in the P-DRO 2:1 problem.}\label{tab:walltime}
\resizebox{\textwidth}{!}{\begin{tabular}{lrrrrr}
\toprule
 & \multicolumn{4}{c}{ms per evaluation} & $\mu$s per evaluation \\
Method & LLO & DRO-70 & DRO 2:1 & P-DRO 2:1 & sphere \\
\midrule
FADE & 4.41 & 2.48 & 3.39 & 6.28 & 0.42 \\
jSO & 4.57 & 2.82 & 3.65 & 6.26 & 0.17 \\
L-SHADE & 5.06 & 3.04 & 3.91 & 8.13 & 0.18 \\
MP-AIDEA\textsuperscript{a} & 65.16 & 51.11 & 34.69 & -- & 29.40 \\
BBO adaptive DE/rand/1/bin, RL & 7.32 & 1.38 & 3.62 & 7.53 & 0.34 \\
BBO DE/rand/1/bin & 7.65 & 2.05 & 2.10 & 3.70 & 0.28 \\
BBO DE/rand/2/bin & 3.16 & 1.45 & 1.78 & 3.34 & 0.27 \\
\bottomrule
\end{tabular}}
\end{table}
\section{Discussion}\label{sec:discussion}

In this section, we discuss the results in the light of the methods used in the literature for these transfers, and we state the limitations of the study.

The transfers of the LLO and DRO 2:1 problems were obtained in the literature by grid searches followed by gradient-based optimisation: about $4.7\times10^{7}$ first guesses in \citet{topputo2013optimal}, $9.3\times10^{7}$ initial conditions in \citet{oshima2019low}, and $6.5\times10^{7}$ forward and $6.5\times10^{9}$ backward segments in \citet{wang2025mechanism}, each search followed by direct transcription or multiple shooting of the selected candidates. A run of FADE uses $4\times10^{5}$ evaluations, that is, 5 to $9\times10^{6}$ propagations; in the LLO, 21 of its 48 runs reach the cheapest transfer of \citet{topputo2013optimal}, and in the DRO 2:1 problem 45 of 48 runs are within 1\% of the minimum of \citet{wang2025mechanism}. This is not a like-for-like comparison, and it should not be read as a replacement of the grid searches: those works map all the families and their structure over the whole range of flight times, which is their aim, while FADE looks for the cheapest transfer and collects a front of solutions along the way. The results show that a metaheuristic whose outer search uses no gradients and no grid search of the space (the targeting inside each evaluation uses secant or Newton steps) reaches the cheapest transfer of \citet{topputo2013optimal} in a large fraction of its runs, and comes within 1\% of the minimum of \citet{wang2025mechanism} in almost all of them, provided that the algorithm keeps the families apart. They do not show that the transfers found are global optima of the problems. In the LLO, with 21 of 48 runs that reach the reference, eight independent runs, which take about half an hour each on one core of a dedicated machine and can run in parallel on a workstation (Sect.~\ref{sec:cost}), reach it with a probability of about 99\% (from 94\% to 99.9\% with the 95\% interval of the fraction of successes), if the runs are independent and behave in the same way.

The comparison with the adaptive DEs shows where the gain comes from. jSO and L-SHADE start from the same sample pool as FADE and use the same repaired objective, and they are fast: in the LLO, they reach the level of 3820 m/s as early as FADE. They stall there, while FADE continues, and the ablation shows that the archive of families is the mechanism that allows it, with differences of 36--84 m/s in the median when it is removed. Restarting jSO from new points of the pool does not give this gain, while adding the archive to the restarted jSO lowers its $\Delta v$ by 2.8 and 18.1 m/s in the LLO and DRO 2:1 problems (medians of the paired differences); in the LLO, however, this simpler version remains 32.7 m/s above FADE, a difference that is detected when the runs that are not verified are taken at their $\Delta v$ at $10^{-12}$ (Sect.~\ref{sec:ablation}). The lunar-encounter pool and its injection during the search act mainly on the front, and no effect of the other mechanisms is detected with 400\,000 evaluations. The DEs of BlackBoxOptim and MP-AIDEA have the worst ranks (4.55 to 7.89), and the DEs of BlackBoxOptim have higher medians than jSO and L-SHADE in the five DRO problems. Part of the difference may come from the Baldwinian repair, since their populations keep the original points; we did not run them with the Lamarckian repair. MP-AIDEA, designed for space trajectories, is the slowest method and ranks among the worst in $\Delta v$. A possible reason is that its finite-difference local searches spend a large part of the budget on an objective that the repair makes only piecewise smooth, but we did not investigate it further.

The cheapest transfers are also sensitive to the departure. A change of $10^{-10}$ in $\beta$ moves the periselene of the cheapest LLO transfer of FADE by 8.0 km and changes its $\Delta v$ by 5.1 m/s, while the same change moves the periselene of the solution (x) of \citet{topputo2013optimal} by 0.6 km and changes its $\Delta v$ by 0.4 m/s; with the decision vectors rounded to ten significant digits, the arrival is missed by 7 to 16\,000 km (Sect.~S7 of the supplementary material). Differences of a few m/s between these transfers are therefore meaningful as a test of the optimiser, but not necessarily for a mission, in which the corrections needed to fly a sensitive transfer may cost more than the difference. An optimiser that looks only for the lowest $\Delta v$ may prefer the most sensitive transfers, and the search for transfers that are cheap and less sensitive, by robust optimisation, is left for future work.

The study has limitations. First, the methods compared are single-objective, and the front of flight time and $\Delta v$ is collected in the same way for all of them, although FADE also works on it during the search (Sect.~\ref{sec:stats}); multi-objective methods, which would treat the front as the aim of the search, were not tested. Second, the model is planar, and the DROs of the CR3BP are used as targets in the PBRFBP, where they are not invariant, so that, in these four problems, the transfers reach the curve of the DRO with its velocity and do not end on an orbit of the PBRFBP; we followed this convention to allow comparison with \citet{wang2025mechanism}, and we added the transfer to the periodic orbit of the PBRFBP to have one problem with a true orbit of the model, on which the conclusions are the same. Third, the repair of the arrival condition is specific to two-impulse transfers with one or two conditions at the arrival; transfers with more impulses or with low thrust would need other repairs, although the archive of families does not depend on it. Fourth, the descriptors of the archive, flight time and departure angle, come from the physics of the departure from a LEO, and the size of its cells was tested only in the LLO; other problems may need other descriptors and other cells. Fifth, the competitors were run with their original settings, of which only the size of the population of jSO and L-SHADE was checked (Sect.~\ref{sec:competitors}), and the local search of MP-AIDEA is the SLSQP method of SciPy, not the one used by its authors. Finally, the options of FADE were chosen on problems of the same kind as the test problems, and five of the six test problems were seen during the design (Sect.~\ref{sec:design}); the P-DRO 2:1 problem, the only one not seen, gives the same conclusions, but six two-impulse problems in the same model do not show how FADE behaves on other classes of problems.
\section{Conclusions}\label{sec:conclusions}

In this work, we proposed FADE, a differential evolution for two-impulse Earth--Moon transfers whose solutions are organised in many families, and we compared it with nine methods on six problems of the planar bicircular restricted four-body problem: the transfer to a low lunar orbit of \citet{topputo2013optimal}, transfers to three DROs of the CR3BP, the transfer to the 2:1 DRO of \citet{wang2025mechanism} and the transfer to a periodic orbit of the bicircular model in the same resonance. FADE keeps candidate families apart in an archive of cells over the flight time and the departure angle, drives an adaptive DE with a portfolio of strategies that take their vectors from the population and from the archive, and starts the search from a sample pool built from the two-body geometry of the lunar encounter. In all the problems, the arrival condition is solved inside each evaluation by secant or Newton steps on $\beta$ (and $\delta$ in the P-DRO 2:1 problem), so that the metaheuristics compare feasible transfers whenever the repair succeeds.

With 400\,000 evaluations and 48 runs per method and problem, FADE has the lowest median $\Delta v$ in all six problems, and its $\Delta v$ is lower than that of each of the other methods in each problem, with the difference detected in all 54 paired comparisons; the closest competitors are jSO and L-SHADE, with medians of the paired differences of 2.8 to 51.2 m/s, and the DEs of BlackBoxOptim and MP-AIDEA trail behind them (Friedman mean ranks of 4.55 to 7.89, against 1.82 for FADE). The area under the front of verified transfers is also larger, except against jSO in the four DRO problems with targets of the CR3BP, where no difference was detected. In the LLO, 21 runs of FADE reach the cheapest transfer of \citet{topputo2013optimal}, against none of the other methods, and the best front of FADE passes through the sample (ii) of \citet{oshima2019low}, which is cheaper than the solution of \citet{topputo2013optimal}. In the DRO 2:1 problem, 45 runs of FADE are within 1\% of the minimum of \citet{wang2025mechanism}, and the cheapest transfers found are within 2.1 m/s of it, once the published values are converted to the same units.

The ablation shows that the archive of families is the main mechanism of FADE: without it, $\Delta v$ increases by 36 to 84 m/s (median of the paired differences) in the five problems tested. The lunar-encounter pool and its injection during the search improve mainly the front of solutions. Restarting jSO from new points of the pool does not give the gain of FADE, and adding the archive to the restarted jSO brings it close to FADE in the DRO 2:1 problem but not in the LLO. The repair of the arrival is also needed: with the penalty alone and the same number of propagations, FADE is worse in the LLO by 76 to 90 m/s in the median of the paired differences, and none of its runs reaches the transfer of \citet{topputo2013optimal}. In the LLO, jSO, L-SHADE and the DE/rand/2/bin of BlackBoxOptim reach a common local minimum with about $2\times10^{4}$ evaluations and stay there, while FADE continues to descend; this is the behaviour expected of a method that keeps an archive of families of solutions instead of relying on a single population.

In the LLO, the advantage of FADE grows with the budget: with 50\,000 evaluations the three adaptive DEs have about the same median (3821.0 to 3822.1 m/s), and from 100\,000 to 400\,000 evaluations the median of FADE descends by 41 m/s and the number of its runs that reach the minimum of \citet{topputo2013optimal} grows from 4 to 21, while jSO and L-SHADE do not improve. The cost of the methods is that of the propagations of the repaired evaluations, and a run of FADE with 400\,000 evaluations is estimated to take about half an hour on one core of a dedicated machine. The next steps are the extension to spatial models and to transfers with more impulses, which require other forms of the repair of the arrival condition, and the comparison with multi-objective methods for the front of solutions.

\section*{Supplementary material}
The supplementary material contains the details of the penalty and of the repair (Sect.~S1), the verification of the transfers and the reproducibility of the runs (Sect.~S2), the pseudocode of FADE with the details of its implementation (Sect.~S3, Algorithm~S1, Table~S1), the implementations of the competitors, with two checks of jSO and L-SHADE (Sect.~S4, Table~S2), the design rounds of FADE (Sect.~S5), the complete ablation with 50\,000 evaluations (Sect.~S6, Table~S3) and the decision vectors of the cheapest transfers with 16 significant digits (Sect.~S7, Table~S4).

\section*{CRediT authorship contribution statement}
\textbf{Gabriel A. Carit\'a:} Conceptualization, Methodology, Software, Investigation, Formal analysis, Writing -- original draft. \textbf{Safwan Aljbaae:} Formal analysis, Writing -- review \& editing. \textbf{Let\'icia C. S. de Souza:} Formal analysis, Writing -- review \& editing. \textbf{Antonio F. B. A. Prado:} Formal analysis, Writing -- review \& editing.

\section*{Declaration of competing interest}
The authors declare that they have no known competing financial interests or personal relationships that could have appeared to influence the work reported in this paper.

\section*{Data availability}
The data generated in this study are available from the corresponding author upon reasonable request. The programs used in this study, including those that generate the tables and figures of this paper, will be made available in a public GitHub repository after the acceptance of this paper.

\section*{Declaration of generative AI and AI-assisted technologies in the writing process}
During the preparation of this work the authors used an AI assistant based on a large language model (Claude, Anthropic) in order to help with the writing, revision and paraphrasing of the text and with the verification and debugging of the computer codes. After using this tool, the authors reviewed and edited the content as needed, checked the codes and the results, and take full responsibility for the content of the publication. No figure or image was produced or altered by generative AI; all figures were produced by the authors' programs from the computed data.

\section*{Acknowledgements}
G.A.C.\ is grateful to the S\~ao Paulo Research Foundation (FAPESP), Brazil, grants 2025/07596-3 and 2022/11783-5. A.F.B.A.P.\ thanks the National Council for Scientific and Technological Development (CNPq), Brazil, projects 443116/2023-7, 200489/2026-7 and 201893/2025-8, and the S\~ao Paulo Research Foundation (FAPESP), under grant 2022/11783-5.

\bibliographystyle{elsarticle-num-names}
\bibliography{references}

\end{document}